\documentclass[journal]{IEEEtran}
\usepackage[T1]{fontenc}
\usepackage[utf8]{inputenc}
\usepackage{array}
\usepackage{booktabs}
\usepackage{mathtools}
\usepackage{amsmath}
\usepackage{amssymb}
\usepackage{bm}
\usepackage{amsthm}
\usepackage{graphicx}
\usepackage{algorithm}
\usepackage{algorithmic}
\usepackage{cite}
\usepackage[unicode=true]{hyperref}
\hypersetup{colorlinks=true, allcolors=blue}

\newcommand{\sref}[1]{\ref{#1}}
\newcommand{\meq}[1]{(\ref{#1})}
\newcommand{\mref}[1]{\ref{#1}}

\theoremstyle{plain}
\newtheorem{lemma}{Lemma}
\newtheorem{theorem}{Theorem}
\newtheorem{proposition}{Proposition}
\theoremstyle{definition}

\newtheorem{remark}{Remark}

\begin{document}
\title{Multi-Key Multi-Bit LLM Watermark Recovery From Mixed-Source Text}
\author{Rui~Zhou, Licheng~Zhao, Chao~Shen, and Wenqiang~Pu%
\thanks{Rui Zhou is with the City University of Hong Kong (Dongguan), Dongguan, China, and also with the City University of Hong Kong, Hong Kong (e-mail: \href{mailto:rui.zhou@cityu-dg.edu.cn}{rui.zhou@cityu-dg.edu.cn}).}
\thanks{Licheng Zhao and Chao Shen are with the Shenzhen Research Institute of Big Data, The Chinese University of Hong Kong (Shenzhen), Shenzhen, China (e-mail: \href{mailto:zhaolicheng@sribd.cn}{zhaolicheng@sribd.cn}; \href{mailto:chaoshen@sribd.cn}{chaoshen@sribd.cn}).}
\thanks{Wenqiang Pu is with the Shenzhen Loop Area Institute, Shenzhen, China (e-mail: \href{mailto:wenqiangpu@slai.edu.cn}{wenqiangpu@slai.edu.cn}).}}
\markboth{}{}
\maketitle

\begin{abstract}
Multi-bit watermarks embed a message in the text generated by a large language model (LLM) to trace the text back to its user or model. When a text carries a single message, a verifier holding the secret key can recover the message from all tokens in the text. However, a text can contain the outputs of several watermarking services, e.g., in document rewriting or collaborative programming. In such mixed-source text, tokens carrying different messages and unwatermarked tokens are interleaved, which makes the messages hard to recover.
In this paper, we consider Binomial-type multi-bit watermarks and formulate the joint recovery of all messages as a maximum a posteriori decoding problem. To solve this problem approximately, we propose Chain-VEM, a variational expectation-maximization algorithm that incorporates a hidden Markov model to capture the local persistence of the watermarks.
We prove the convergence of Chain-VEM. We also show that the text length sufficient to recover a message is quadratic in the number of keys if all tokens are used, but linear if only the tokens carrying that message are used. Experiments on synthetic texts and LLM-generated rewrites show that Chain-VEM recovers more messages than the baseline methods, and on synthetic texts its advantage grows with the number of keys.
\end{abstract}


\section{Introduction}
\label{sec:intro}

\IEEEPARstart{M}{ulti-bit} watermarks embed a message in the text generated by a large language model (LLM), and a verifier holding the secret key can recover the message. By contrast, a zero-bit watermark only indicates that a text is watermarked \cite{kirchenbauer2023,aaronson2023,kuditipudi2023}. The embedded message can further be used to trace misuse such as fake news to the user who generated it \cite{yoo2024mpac,qu2025rsbh,weavemark} and to identify the model and version \cite{wang2024ctwl,arcmark}. It can also record the generation time or licensing terms \cite{binomial}, and it supports copyright protection \cite{jiang2024credid} and the regulatory marking of AI-generated content \cite{arcmark}. In each of these applications, the service that generates the text embeds its own message under its own key. Almost all existing schemes and their analyses \cite{he2025die,huang2026optimal} assume that a text comes from one such service and thus carries one message. Yet a text can contain the outputs of several watermarking services, in which case it carries several messages.

Such multi-key mixed-source text, in which segments watermarked under different keys are interleaved with unwatermarked parts, arises naturally as LLMs become common writing tools \cite{liang2025quantifying}. For example, coauthors may each contribute passages from their own watermarked outputs and then edit and extend the text by hand \cite{cohen2025many}, or LLMs from different sources may continue each other's writing \cite{venkatraman2025collabstory}. A later service may also paraphrase or translate part of an earlier watermarked text \cite{luo2025collision}. In collaborative programming, a shared source file can likewise contain code from several coding assistants, whose outputs can be watermarked \cite{guan2024codeip}. As a result, the tokens carrying each message are scattered across the text. Moreover, tokens near segment boundaries can lose their watermark signal, since that signal depends on the preceding tokens \cite[Appendix~D]{weavemark}, \cite[Appendix~B]{wiser}. This setting gives rise to multi-key multi-bit watermark recovery, in which an authorized verifier holding the keys used in the text seeks to recover all embedded messages. For each key, however, only some of the tokens carry its signal, and the verifier does not know which ones.

Mixed-source text makes recovery much harder than in the single-key case. In that setting, each token casts a vote on every message bit, with a weak bias toward the correct value. Counting all votes works because every token carries the signal, so these weakly biased votes combine to reveal the correct bits \cite{binomial}. In mixed-source text, however, counting all votes under a key also includes votes from tokens of other keys and from unwatermarked tokens. These tokens cast random votes that add noise to the count. Since only a fraction of the tokens carry the signal of each key, this noise can exceed the signal and flip the decoded bits. A natural approach is to locate the tokens of each key first and count only their votes. Existing methods locate the segments of a single watermark within human-written text \cite{pan2024waterseeker,wiser}, yet such localization is hard even for a zero-bit watermark \cite{blanchet2026}. With several keys, the verifier must instead identify the signal state of each token, i.e., the key whose signal it carries, if any. Doing so is harder still because the message of each key is also unknown, so the verifier cannot directly tell whether a token's votes agree with that message. Multi-key multi-bit watermark recovery is therefore challenging, and, to our knowledge, no existing work has addressed it.

Several related works involve multiple keys, parties or messages, but their tasks differ from ours. CredID identifies which of several vendors generated a text \cite{jiang2024credid}. However, each text comes from one vendor and carries only one message. Codable watermarks embed information such as the model version or user ID into the generated text \cite{wang2024ctwl}. They can place several messages in one text, one per segment, so the messages do not mix and each segment is decoded independently. Multi-user watermarks trace a text to the users who generated it, even when colluding users mix their outputs \cite{cohen2025many}. They guarantee only that at least one of these users is identified, whereas our task is to recover every message. The remaining works use zero-bit watermarks, which carry no message, so they only detect, locate or attribute them. Randomized key selection uses several keys to resist watermark forgery and rejects a text as non-genuine if more than one key is detected in it \cite{aremu2026}. TextSeal mixes two keys during generation and locates the watermarked regions of a text to trace its provenance \cite{textseal}. Token attribution labels each token of a mixed-source text either with the key under which it was generated or as unwatermarked \cite{zhou2026BLADE}. Unlike these zero-bit works on detection, localization or attribution, our goal is to recover multi-bit messages, a task in which identifying the tokens carrying a key's signal depends on the unknown message bits.

In this paper, we address multi-key multi-bit watermark recovery from mixed-source text by jointly inferring token signal states and unknown messages. Building on expectation-maximization (EM) \cite{dempster1977} and exploiting the local persistence of watermarked segments, we propose shared-chain variational EM (Chain-VEM), which treats both the signal states and the messages as latent variables. The main contributions of this paper are as follows:

\begin{itemize}
\item We introduce multi-key multi-bit watermark recovery from mixed-source text and formulate it as maximum a posteriori (MAP) decoding of all messages. For this problem, we develop two preliminary decoders: an EM algorithm for independent and identically distributed (i.i.d.) signal states, and Interval-Vote, which locates the contiguous segments of each key.
\item We further propose Chain-VEM, which combines the strengths of both preliminary decoders and jointly infers the signal states and messages without intermediate hard bit decisions. A single Markov chain shared by all keys allows neighboring tokens to inform a token's signal state even when its own votes are weak.
\item We prove the convergence of Chain-VEM and derive a text length sufficient to recover a message exactly. This length grows only logarithmically in the message length. In contrast, it grows linearly in the number of keys when the signal states are known, and quadratically when they are ignored.
\item We validate Chain-VEM on synthetic texts and on texts rewritten under multiple keys by each of several language models. It recovers more messages than the baseline methods, and on synthetic texts its advantage grows with the number of keys.
\end{itemize}

The rest of this paper is organized as follows. Section~\ref{sec:prelim} reviews single-key multi-bit watermarking as well as classical EM and variational EM, and Section~\ref{sec:formulation} formulates the recovery problem and introduces two simple decoders. Section~\ref{sec:baselines} presents the two preliminary decoders: EM for i.i.d.\ signal states and Interval-Vote. Section~\ref{sec:cross} derives Chain-VEM, and Section~\ref{sec:theory} proves its convergence, bounds the bit error of weighted votes and derives a text length sufficient for recovery. Section~\ref{sec:experiments} evaluates the decoders on synthetic texts and LLM-generated rewrites, and Section~\ref{sec:conclusion} concludes the paper.

\section{Background}
\label{sec:prelim}

This section reviews how a multi-bit message is embedded in generated text under a single key and how a verifier recovers it. It then summarizes classical EM and variational EM, two iterative algorithms for fitting models with latent variables.

\subsection{Single-Key Embedding}
\label{sec:embedding}

An LLM generates text one token at a time. At each position $t$, it produces a next-token prediction distribution $\bm p_t$ over a vocabulary $\mathcal V$; without a watermark, it samples the next token $x_t$ from this distribution:
\begin{equation}
\label{eq:plain-sampling}
\Pr(x_t=v)=p_t(v),\qquad v\in\mathcal V.
\end{equation}

The Binomial watermark \cite{binomial} embeds a multi-bit message under a single secret key by biasing this sampling process: it assigns pseudorandom bits to every candidate token and shifts probability mass toward tokens whose bits agree with the message. Let $\bm m\in\{0,1\}^L$ be the $L$-bit message. Using the secret key, the encoder hashes each candidate token $v\in\mathcal V$ and the context window $\bm c_t$ (the tokens immediately preceding position $t$) into pseudorandom bits $\bm\beta_t(v)\in\{0,1\}^L$. We treat these bits as independent and uniform across (context, token) pairs. To embed $\bm m$, the encoder instead samples the next token from
\begin{equation}
\label{eq:embed}
\Pr(x_t=v)\ \propto\ p_t(v)\exp\Bigl(\delta\sum_{i=1}^L\mathbb I\{\beta_{t,i}(v)=m_i\}\Bigr),
\end{equation}
where $\delta>0$ is the watermark strength and $\mathbb I\{\cdot\}$ is the indicator function. Compared with \eqref{eq:plain-sampling}, tokens that agree with $\bm m$ in more bits gain probability relative to those that agree in fewer. Table~\ref{tab:embed} illustrates this with a toy example for $\bm m=(1,0,1)$.

\begin{table}[!h]
\centering
\caption{Toy example: sampling probabilities of four candidate tokens ($\delta=1$)}
\label{tab:embed}
\begin{tabular}{ccccc}
\toprule
$v$ & $p_t(v)$ & $\bm\beta_t(v)$ & Agreeing bits & $\Pr(x_t=v)$\\
\midrule
$a$ & $0.4$ & $(0,0,1)$ & $2$ & $0.298$\\
$b$ & $0.3$ & $(1,0,1)$ & $3$ & $0.607$\\
$c$ & $0.2$ & $(0,1,0)$ & $0$ & $0.020$\\
$d$ & $0.1$ & $(1,1,1)$ & $2$ & $0.074$\\
\bottomrule
\end{tabular}
\end{table}

As a result, each pseudorandom bit of the sampled token $x_t$ agrees with the corresponding bit of $\bm m$ with probability $\frac12+\eta_t$. The bias $\eta_t\ge0$ is the same for all bits and depends on $\delta$, $L$ and $\bm p_t$. With $\delta=0$, \eqref{eq:embed} reduces to \eqref{eq:plain-sampling}, so the sampled token does not depend on its bits and $\eta_t=0$.

\subsection{Single-Key Recovery}
\label{sec:recovery}

Recovery uses this bias: a single token agrees with $\bm m$ in each bit only slightly more often than not, but over many tokens these agreements add up and reveal the message. For a text of $n$ tokens, only the sampled token $x_t$ and its context window are available at each position $t=1,\dots,n$, so the verifier uses the secret key to recompute $\bm\beta_t(x_t)$. The bits of the other candidate tokens play no role in recovery. The verifier maps each of the recomputed bits to a sign,
\begin{equation}
\label{eq:votes}
y_{t,i}=2\beta_{t,i}(x_t)-1\in\{-1,+1\},\qquad i=1,\dots,L,
\end{equation}
which is the vote of token $t$ on bit $i$: $+1$ supports $m_i=1$, and $-1$ supports $m_i=0$. The votes form the $n\times L$ vote matrix $\bm Y$, with one row per token and one column per bit. The sum of a column is the number of tokens that support $1$ minus the number that support $0$. The majority vote therefore decides each bit by the sign of its column sum, breaking ties in favor of $0$:
\begin{equation}
\label{eq:majority}
\hat m_i=\mathbb I\Bigl\{\sum_{t=1}^ny_{t,i}>0\Bigr\},\qquad i=1,\dots,L.
\end{equation}

Table~\ref{tab:votes} gives a toy vote matrix $\bm Y$ for $\bm m=(1,0,1)$ with $n=5$ tokens. Each token agrees with $\bm m$ in some bits but not all, yet the majority vote \eqref{eq:majority} over each column still recovers $\bm m$.

\begin{table}[!h]
\centering
\caption{Toy example: vote matrix $\bm Y$ and the majority vote \eqref{eq:majority}}
\label{tab:votes}
\begin{tabular}{lrrr}
\toprule
 & $i=1$ & $2$ & $3$\\
\midrule
$t=1$ & $+1$ & $-1$ & $-1$\\
$2$ & $+1$ & $+1$ & $+1$\\
$3$ & $-1$ & $-1$ & $+1$\\
$4$ & $+1$ & $+1$ & $+1$\\
$5$ & $+1$ & $-1$ & $-1$\\
\midrule
Column sum & $+3$ & $-1$ & $+1$\\
Decision $\hat m_i$ & $1$ & $0$ & $1$\\
\bottomrule
\end{tabular}
\end{table}

From Section~\ref{sec:embedding}, a single vote agrees with the corresponding message bit with probability $\frac12+\eta_t$, i.e., $\Pr(y_{t,i}=\tilde m_i)=\frac12+\eta_t$, where $\tilde m_i=2m_i-1\in\{-1,+1\}$ is the signed form of bit $m_i$. The majority vote uses the votes only through the column sums. The mean $2\tilde m_i\sum_{t=1}^n\eta_t$ of a column sum depends on the biases only through their average $\eta$ over the text, called the vote bias of the key. The single-key vote model therefore replaces each $\eta_t$ by $\eta$ and treats the votes as independent, each agreeing with the corresponding message bit with probability
\begin{equation}
\label{eq:vote-single}
\Pr\bigl(y_{t,i}=\tilde m_i\bigr)=\tfrac12+\eta,\qquad\eta\in(0,\tfrac12).
\end{equation}
Since $\eta_t$ depends on $\delta$, $L$ and $\bm p_t$, keys used with different LLMs or watermark strengths can have different vote biases. The majority vote requires no knowledge of $\eta$, which the verifier cannot compute because it has access to neither the LLM nor the prompt \cite{li2025statistical}. Lemma~\ref{lem:majority} shows that the majority vote is nevertheless optimal under this model and that its error probability on each bit decays exponentially in the number $n$ of tokens.

\begin{lemma}
\label{lem:majority}
Under the single-key vote model \eqref{eq:vote-single} with a uniform prior on $\bm m$, the majority vote \eqref{eq:majority} is a MAP decoder of $\bm m$ for every $\eta\in(0,\frac12)$. Its bit error, i.e., the probability $\xi_n=\Pr(\hat m_i\ne m_i)$ of deciding bit $i$ incorrectly from the $n$ votes on this bit, is the same for every $i$ and satisfies $\xi_n\le e^{-2n\eta^2}$.
\end{lemma}
\begin{IEEEproof}
See Appendix~\sref{app:lemma}.
\end{IEEEproof}

\subsection{Classical EM and Variational EM}
\label{sec:em-vem}

EM is a classical tool for maximum likelihood estimation (MLE) with missing data or latent variables, e.g., for heavy-tailed time series \cite{zhou2020var}. We review the framework of maximizing a lower bound on the log-likelihood \cite{neal1998}, of which classical EM \cite{dempster1977} and variational EM \cite{jordan1999} are two instances.

Consider observations $\bm Y$, latent variables $\bm h$ and parameters $\bm\theta$ with joint distribution $p(\bm Y,\bm h;\bm\theta)$. The MLE problem is
\begin{equation}
\label{eq:ml-latent}
\underset{\bm\theta}{\text{maximize}}\quad \ell(\bm\theta)=\log p(\bm Y;\bm\theta).
\end{equation}
\begin{figure}[!t]
\centering
\includegraphics{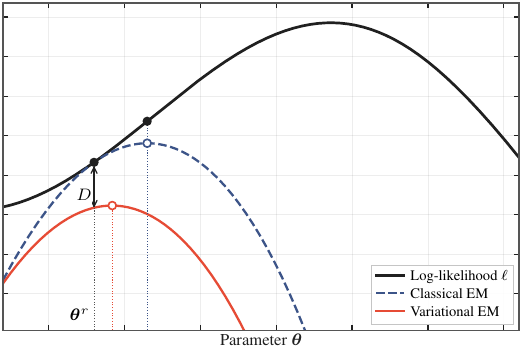}
\caption{Lower bounds $\mathcal F(q^{r},\bm\theta)$ constructed at $\bm\theta^{r}$ and their maximizers $\bm\theta^{r+1}$ for classical EM and variational EM. Here $D$ is the divergence in \eqref{eq:gap}; in classical EM, maximizing the tight lower bound increases $\ell$.}
\label{fig:bounds}
\end{figure}
Maximizing $\ell$ directly is often challenging, because $\ell$ may have no closed form or may remain difficult to optimize even when one exists. One can instead maximize a lower bound on $\ell$. For any distribution $q$ of $\bm h$, Bayes' rule $p(\bm Y;\bm\theta)=p(\bm Y,\bm h;\bm\theta)/p(\bm h|\bm Y;\bm\theta)$ gives
\begin{equation}
\label{eq:gap}
\begin{aligned}
\ell(\bm\theta)&=\mathbb E_q\Bigl[\log\frac{p(\bm Y,\bm h;\bm\theta)}{q(\bm h)}\Bigr]+\mathbb E_q\Bigl[\log\frac{q(\bm h)}{p(\bm h|\bm Y;\bm\theta)}\Bigr]\\
&=\mathcal F(q,\bm\theta)+D\bigl(q\,\Vert\,p(\bm h|\bm Y;\bm\theta)\bigr),
\end{aligned}
\end{equation}
where $D(\cdot\,\Vert\,\cdot)$ is the Kullback--Leibler divergence and
\begin{equation}
\label{eq:lower-bound}
\mathcal F(q,\bm\theta)=\mathbb E_q\bigl[\log p(\bm Y,\bm h;\bm\theta)\bigr]-\mathbb E_q\bigl[\log q(\bm h)\bigr].
\end{equation}
Since $D\ge0$, we have $\mathcal F(q,\bm\theta)\le\ell(\bm\theta)$ for every $q$, with equality if and only if $q(\bm h)=p(\bm h|\bm Y;\bm\theta)$; $\mathcal F$ is known as the evidence lower bound (ELBO).

This lower bound can be maximized alternately over $q$, within a family $\mathcal Q$ of distributions, and over $\bm\theta$:
\begin{align}
\text{E-step:}\quad&q^{r}\in\arg\max_{q\in\mathcal Q}\,\mathcal F(q,\bm\theta^{r})\nonumber\\
&\phantom{q^{r}}=\arg\min_{q\in\mathcal Q}\,D\bigl(q\,\Vert\,p(\bm h|\bm Y;\bm\theta^{r})\bigr),\label{eq:em-e}\\
\text{M-step:}\quad&\bm\theta^{r+1}\in\arg\max_{\bm\theta}\,\mathcal F(q^{r},\bm\theta)\nonumber\\
&\phantom{\bm\theta^{r+1}}=\arg\max_{\bm\theta}\,\mathbb E_{q^{r}}\bigl[\log p(\bm Y,\bm h;\bm\theta)\bigr],\label{eq:em-m}
\end{align}
where the superscript $r$ indexes the iterations. Here, the equalities in \eqref{eq:em-e} and \eqref{eq:em-m} follow from \eqref{eq:gap} and \eqref{eq:lower-bound}, respectively: the E-step fits $q$ to the posterior within $\mathcal Q$, and the M-step maximizes the expected complete-data log-likelihood. Each step maximizes $\mathcal F$ over one argument with the other fixed, so $\mathcal F$ never decreases.

If $\mathcal Q$ contains all distributions, the E-step attains $D=0$ at the exact posterior $q^{r}(\bm h)=p(\bm h|\bm Y;\bm\theta^{r})\propto p(\bm Y,\bm h;\bm\theta^{r})$, and the scheme reduces to classical EM \cite{dempster1977}. In its original formulation, the E-step computes the expectation in \eqref{eq:em-m} as a function of $\bm\theta$, which requires the posterior from \eqref{eq:em-e}. The M-step then maximizes this expectation, which gives the expectation (E) and maximization (M) steps their names. The bound is tight after each E-step, so $\ell(\bm\theta^{r+1})=\mathcal F(q^{r+1},\bm\theta^{r+1})\ge\mathcal F(q^{r},\bm\theta^{r+1})\ge\mathcal F(q^{r},\bm\theta^{r})=\ell(\bm\theta^{r})$, i.e., the log-likelihood never decreases (Fig.~\ref{fig:bounds}). Under mild conditions, every limit point of the iterates is a stationary point of $\ell$ \cite{wu1983}.

The exact posterior, however, is a joint distribution of all latent variables, and computing it often takes time exponential in their number. Variational EM therefore restricts $\mathcal Q$ to a tractable family, as in variational methods that approximate an optimization over functions (here, probability distributions) \cite{jordan1999}. A common choice is the mean-field approximation, under which $\mathcal Q$ consists of the distributions that factorize over blocks of latent variables. For example, with two blocks $\bm h=(\bm h_1,\bm h_2)$, these are the distributions $q(\bm h)=q_1(\bm h_1)q_2(\bm h_2)$, where the factors $q_1$ and $q_2$ are distributions of $\bm h_1$ and $\bm h_2$, respectively. For the E-step \eqref{eq:em-e}, maximizing $\mathcal F$ over one factor with the other fixed is often straightforward and gives \cite[eq.~(10.9)]{bishop2006}
\begin{align}
q_1(\bm h_1)&\propto\exp\bigl(\mathbb E_{q_2}\bigl[\log p(\bm Y,\bm h_1,\bm h_2;\bm\theta^{r})\bigr]\bigr),\label{eq:mf-1}\\
q_2(\bm h_2)&\propto\exp\bigl(\mathbb E_{q_1}\bigl[\log p(\bm Y,\bm h_1,\bm h_2;\bm\theta^{r})\bigr]\bigr).\label{eq:mf-2}
\end{align}
Compared with the exact posterior of classical EM, $q^{r}(\bm h)\propto\exp(\log p(\bm Y,\bm h;\bm\theta^{r}))$, each update averages $\log p(\bm Y,\bm h;\bm\theta^{r})$ over the other block and is the unique maximizer of $\mathcal F$ over the corresponding factor. Details are given in Appendix~\sref{app:meanfield}. Variational EM then iteratively updates $q_1$ by \eqref{eq:mf-1}, $q_2$ by \eqref{eq:mf-2} and $\bm\theta$ by \eqref{eq:em-m}, each with the others fixed, so $\mathcal F$ still never decreases. Since $\max_{q\in\mathcal Q}\mathcal F(q,\bm\theta)\le\ell(\bm\theta)$, variational EM maximizes a lower bound on $\ell$ and solves the MLE problem \eqref{eq:ml-latent} approximately, whereas classical EM targets \eqref{eq:ml-latent} itself.

\section{Problem Formulation}
\label{sec:formulation}

This section first introduces a signal model for a text whose tokens may be watermarked under different keys, and then formulates the recovery of all messages as MAP decoding. It closes with two simple decoders, the Oracle and Full-Vote.

\subsection{Signal Model}
\label{sec:mixed-model}

Consider a text of $n$ LLM tokens $x_1,\dots,x_n$. Some of these tokens are generated as in Section~\ref{sec:embedding}, but under $K$ different keys, while the rest are unwatermarked. All keys share the same tokenizer and the same hashing scheme for generating pseudorandom bits, whereas the LLM and the watermark strength may differ across keys. Each token is generated under at most one key, referred to as its source, and embeds only the message of that key. Denote by $\bm m_k\in\{0,1\}^L$ the message embedded under key $k$, and let $\bm m=(\bm m_1,\dots,\bm m_K)$ collect all messages. With the pseudorandom bits of each key, the votes \eqref{eq:votes} of all tokens form an $n\times L$ matrix per key, as in Section~\ref{sec:recovery}. Stacking these $K$ matrices gives the $n\times K\times L$ vote array, still denoted by $\bm Y$, whose entry $y_{t,k,i}$ is the vote of token $t$ on bit $i$ of key $k$.

\begin{figure}[!t]
\centering
\includegraphics{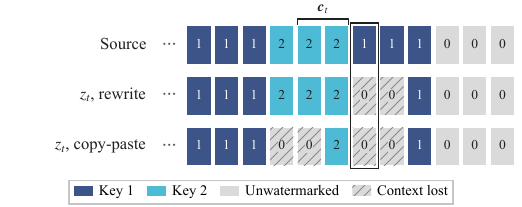}
\caption{Sources and signal states $z_t$ under rewriting and copy-paste. The bracket marks the context window $\bm c_t$ of the outlined token.}
\label{fig:channel}
\end{figure}

The signal state $z_t\in\{0,1,\dots,K\}$ of token $t$ denotes the key whose signal the token carries, in which case the token is called a signal token of that key. If token $t$ carries no signal, e.g., when it is unwatermarked, then $z_t=0$. A watermarked token also has $z_t=0$ when its context window has changed since it was generated, because its pseudorandom bits are then recomputed from a different context. Fig.~\ref{fig:channel} shows two such cases with context windows of two tokens. In the first case, three tokens of a text watermarked under key~1 are rewritten under key~2. The rewritten tokens are generated in their current context and retain the signal of key~2. The next two tokens of key~1, however, now have tokens of key~2 in their context windows and lose the signal of key~1. In the second case, the same segments (runs of consecutive tokens with the same source) are generated separately and then copy-pasted together. The first two tokens after each junction thus lose their signal.

The state sequence $\bm z=(z_1,\dots,z_n)$ and the messages $\bm m$ are unknown to the verifier and are modeled as random. We assume that $\bm m$ is uniformly distributed on $\{0,1\}^{KL}$ and independent of $\bm z$, i.e., which tokens carry the signal of which key does not depend on the messages. Given $\bm z$ and $\bm m$, the mixed-key vote model assumes that the votes are independent, with
\begin{equation}
\label{eq:vote-model}
\Pr\bigl(y_{t,k,i}=\tilde m_{k,i}\big|\bm z,\bm m\bigr)=\tfrac12+\eta_k\,\mathbb I\{z_t=k\},
\end{equation}
where $\tilde m_{k,i}=2m_{k,i}-1$ is the signed form of bit $m_{k,i}$. Only the votes of a signal token under its own key are thus biased, as in \eqref{eq:vote-single} with vote bias $\eta_k$. All other votes are fair (i.e., unbiased), since their pseudorandom bits played no part in choosing the token \cite{kirchenbauer2023,fernandez2023three}. The unknowns of this model besides $\bm z$ and $\bm m$ are the vote biases $\eta_1,\dots,\eta_K$ and the distribution of $\bm z$, whose form we leave unspecified. We collect them in the parameter $\bm\theta$ and hereafter include $\bm\theta$ explicitly in the probabilities that depend on it, e.g., $\Pr(\bm z;\bm\theta)$ for the distribution of $\bm z$.

\subsection{MAP Decoding of All Messages}
\label{sec:joint}

In this paper, we consider the recovery of all $K$ messages $\bm m$ from the vote array $\bm Y$ of such a mixed-source text. The verifier holds the $K$ keys, but since the tokens of all keys are mixed in one text, it does not know which key's signal, if any, each token carries. We formulate this recovery problem as MAP decoding.

By \eqref{eq:vote-model}, given $z_t=j$ and $\bm m$, the votes ${\bm Y_t=(y_{t,k,i})_{k,i}}$ of token $t$ have probability
\begin{equation}
\label{eq:token-lik}
\begin{aligned}
&\Pr(\bm Y_t|z_t=j,\bm m;\bm\theta)\\
&\quad=\prod_{k=1}^K\prod_{i=1}^L\bigl(\tfrac12+\eta_k\,\mathbb I\{j=k\}\,y_{t,k,i}\tilde m_{k,i}\bigr)\\
&\quad=2^{-KL}\prod_{i=1}^L\bigl(1+2\eta_jy_{t,j,i}\tilde m_{j,i}\bigr),
\end{aligned}
\end{equation}
where $\eta_0=0$ and $y_{t,k,i}\tilde m_{k,i}$ is $+1$ for an agreeing vote and $-1$ otherwise. Thus, the probability increases with the number of agreeing votes under key $j$ when $j\ge1$, and does not depend on $\bm m$ when $j=0$. The distribution of $\bm Y$ given $\bm m$ is then
\begin{equation}
\label{eq:lik}
\begin{aligned}
\Pr(\bm Y|\bm m;\bm\theta)&=\sum_{\bm z}\Pr(\bm z|\bm m;\bm\theta)\Pr(\bm Y|\bm z,\bm m;\bm\theta)\\
&=\sum_{\bm z}\Pr(\bm z;\bm\theta)\prod_{t=1}^n\Pr(\bm Y_t|z_t,\bm m;\bm\theta).
\end{aligned}
\end{equation}

Since $\bm m$ is uniformly distributed, its posterior probability given the votes is proportional to $\Pr(\bm Y|\bm m;\bm\theta)$. The MAP decoder maximizes this posterior, i.e., solves
\begin{equation}
\label{eq:map}
\underset{\bm m\in\{0,1\}^{KL}}{\text{maximize}}\quad \log\Pr(\bm Y|\bm m;\bm\theta),
\end{equation}
and thus coincides with the maximum likelihood (ML) decoder of $\bm m$. Among all decoders, it has the smallest error probability $\Pr(\hat{\bm m}\neq\bm m)$ \cite[Ch.~3]{kay1998detection}. However, problem \eqref{eq:map} faces two obstacles.
\begin{enumerate}
\item \emph{Unknown parameters.} Since $\bm\theta$ is unknown, the objective of \eqref{eq:map} cannot be evaluated, so the problem cannot be solved as stated. The vote biases depend on $\delta$, $L$ and the next-token prediction distributions under each key (Section~\ref{sec:embedding}), and the distribution of $\bm z$ depends on how the text was assembled. These nuisance parameters must therefore be inferred from the same text.
\item \emph{Exponential search.} Even when $\bm\theta$ is known, solving \eqref{eq:map} exactly is computationally prohibitive. Its solution is in general not given by a majority vote on each bit, because the sum over state sequences in \eqref{eq:lik} couples the bits. Whether a token carries a key's signal depends on how its votes agree with all bits of $\bm m$. A direct approach thus requires searching over all $2^{KL}$ message combinations, e.g., $2^{64}$ for two $32$-bit messages.
\end{enumerate}

\subsection{Two Simple Decoders}
\label{sec:fullvote}

This subsection introduces the Oracle and the naive Full-Vote decoder. The Oracle is given the signal states, i.e., it knows which tokens carry the signal of each key. With this knowledge, problem \eqref{eq:map} splits into $K$ independent single-key problems, one for the signal tokens of each key. By Lemma~\ref{lem:majority}, each of these problems is solved by the majority vote \eqref{eq:majority} over the corresponding signal tokens, regardless of $\bm\theta$:
\begin{equation}
\label{eq:oracle}
\hat m_{k,i}^{\rm oracle}=\mathbb I\Bigl\{\sum_{t:\,z_t=k}y_{t,k,i}>0\Bigr\}.
\end{equation}
The Oracle is thus the optimal decoder when the signal states are known. Although such information is unavailable in practice, the Oracle provides an upper bound on the accuracy of recovering all messages under the mixed-key vote model.

Full-Vote, in contrast, does not attempt to infer the signal states. For each key, it assumes that all tokens carry the signal of that key. A token without this signal is thereby treated as one whose watermark happens to be weak. Full-Vote then decodes each key by the majority vote \eqref{eq:majority} over all tokens:
\begin{equation}
\label{eq:fullvote}
\hat m_{k,i}^{\rm full}=\mathbb I\Bigl\{\sum_{t=1}^ny_{t,k,i}>0\Bigr\}.
\end{equation}
Full-Vote is the simplest way to recover all messages. By \eqref{eq:vote-model}, however, tokens of the other keys and those with ${z_t=0}$ cast fair votes under key $k$. These votes carry no information about the message of key $k$ and dilute its signal in the sums of \eqref{eq:fullvote}. Full-Vote is thus a naive baseline at the other extreme from the Oracle.

\section{Preliminary Approaches}
\label{sec:baselines}

The Oracle and Full-Vote apply the same majority vote, but the Oracle counts only the signal tokens of each key, whereas Full-Vote counts all tokens. Since the signal states are unknown in practice, a natural way to improve on Full-Vote is to infer them from the votes. This section considers two cases, which lead to two preliminary decoders. When the signal states are i.i.d., classical EM applies directly, with the messages treated as parameters. When they persist over runs of consecutive tokens, we develop a heuristic decoder, Interval-Vote, which locates the intervals supporting each key and decodes the key from those intervals.

\subsection{EM for i.i.d.\ Signal States}
\label{sec:em-hard}

When the signal states are i.i.d., the factor $\Pr(\bm z;\bm\theta)$ in \eqref{eq:lik} becomes ${\prod_{t=1}^n\pi_{z_t}}$, where the mixing proportions $\bm\pi=(\pi_0,\pi_1,\dots,\pi_K)$ give the fraction of tokens in each state. In this i.i.d.\ mixture, the parameter $\bm\theta$ reduces to $(\bm\pi,\eta_1,\dots,\eta_K)$. We further treat the messages $\bm m$ as unknown parameters, like $\bm\theta$, so that problem \eqref{eq:map} becomes the joint MLE of $\bm m$ and $\bm\theta$:
\begin{equation}
\label{eq:ml-iid}
\underset{\bm m\in\{0,1\}^{KL},\,\bm\theta}{\text{maximize}}\quad \sum_{t=1}^n\log\sum_{j=0}^K\pi_j\Pr(\bm Y_t|z_t=j;\bm m,\bm\theta).
\end{equation}
We solve \eqref{eq:ml-iid} by EM with the signal states as latent variables. Its E-step and M-step are given below and derived in Appendix~\sref{app:em}.

\emph{E-step.} In the i.i.d.\ mixture, the posterior of $\bm z$ at $(\bm m^{r},\bm\theta^{r})$ factorizes over the tokens, and that of token $t$ is
\begin{equation}
\label{eq:estep}
\begin{split}
g^{r}_{t,k}&=\Pr\bigl(z_t=k|\bm Y_t;\bm m^{r},\bm\theta^{r}\bigr)\\
&=\frac{\pi^{r}_k\Pr\bigl(\bm Y_t|z_t=k;\bm m^{r},\bm\theta^{r}\bigr)}{\sum_{j=0}^K\pi^{r}_j\Pr\bigl(\bm Y_t|z_t=j;\bm m^{r},\bm\theta^{r}\bigr)},
\end{split}
\end{equation}
for $k=0,1,\dots,K$. Here $g^{r}_{t,k}$ is the probability that token $t$ carries the signal of key $k$ (or no signal when $k=0$), given its votes. The expected complete-data log-likelihood then depends on the votes only through the expected statistics
\begin{equation}
\label{eq:estat}
\hat n^{r}_k=\sum_{t=1}^ng^{r}_{t,k},\qquad w^{r}_{k,i}=\sum_{t=1}^ng^{r}_{t,k}\,y_{t,k,i},
\end{equation}
i.e., the expected number of tokens in state $k$ and the weighted votes on bit $i$ of key $k$.

\emph{M-step.} Maximizing the expected complete-data log-likelihood over $(\bm m,\bm\theta)$ gives
\begin{align}
\pi^{r+1}_k&=\frac{\hat n^{r}_k}{n},\qquad\eta^{r+1}_k=\frac{\sum_{i=1}^L\lvert w^{r}_{k,i}\rvert}{2L\,\hat n^{r}_k},\label{eq:mstep-pi}\\
m^{r+1}_{k,i}&=\mathbb I\bigl\{w^{r}_{k,i}>0\bigr\}.\label{eq:mstep-m}
\end{align}
The EM decoder alternates between the two steps, starting from the Full-Vote decision \eqref{eq:fullvote}, as summarized in Algorithm~\ref{alg:em}.

\begin{algorithm}[!t]
\caption{EM Decoder for i.i.d.\ Signal States}
\label{alg:em}
\begin{algorithmic}[1]
\REQUIRE votes $\bm Y$; maximum number of iterations $I$.
\STATE Initialize $\bm\theta$ and $\bm m$.
\FOR{$r=0,1,\ldots,I-1$}
\STATE \emph{E-step:} compute $g_{t,k}$, $\hat n_k$ and $w_{k,i}$ by \eqref{eq:estep} and \eqref{eq:estat}.
\STATE \emph{M-step:} update $\bm\theta$ and $\bm m$ by \eqref{eq:mstep-pi} and \eqref{eq:mstep-m}.
\STATE Terminate if converged.
\ENDFOR
\ENSURE messages $\hat{\bm m}=\bm m$.
\end{algorithmic}
\end{algorithm}

EM makes a hard decision on each bit in every iteration, and these decisions can reinforce themselves. The posteriors \eqref{eq:estep} are computed using the current bit estimates and thus favor tokens whose votes agree with those estimates, so the update \eqref{eq:mstep-m} tends to reproduce the same bits. EM can therefore stop at a fixed point with incorrect bits, even when flipping one of them would increase the likelihood.

\subsection{Interval-Vote for Persistent Signal States}
\label{sec:segment}

When the signal states persist over runs of consecutive tokens, the signal tokens of each key form intervals. Interval-Vote exploits this persistence: it locates the intervals supporting each key (i.e., whose votes reflect that key's message) and decodes the key by majority vote over those intervals.

Interval-Vote is iterative, and each of its rounds has two steps. It first locates the supporting intervals of each key from the current message estimates $\bm m^{r}$. To decide bit $i$ of key $k$, it scores each token by how well its votes on the other bits agree with the current message estimate for key $k$,
\begin{equation}
\label{eq:seg-score}
s^{r}_{t,k,i}=\frac{1}{L-1}\sum_{i'\neq i}y_{t,k,i'}\tilde m^{r}_{k,i'},
\end{equation}
and selects the intervals for this bit by
\begin{equation}
\label{eq:seg-intervals}
\mathcal I^{r}_{k,i}\in\arg\max_{\mathcal I\subseteq\{1,\ldots,n\}}\ \sum_{t\in\mathcal I}s^{r}_{t,k,i}-\kappa\lvert\mathcal I\rvert-\lambda J(\mathcal I),
\end{equation}
where $\lvert\mathcal I\rvert$ is the number of tokens in $\mathcal I$, $J(\mathcal I)$ is the number of maximal runs of consecutive tokens in $\mathcal I$, and the token cost ${\kappa\ge0}$ and the interval cost ${\lambda\ge0}$ are tuning parameters. Dynamic programming over the tokens solves \eqref{eq:seg-intervals} exactly, as for the related segmentation problems of \cite{csuros2004,jackson2005}. Interval-Vote then decides bit $i$ of key $k$ by the majority vote \eqref{eq:majority} over $\mathcal I^{r}_{k,i}$, or over all tokens if $\mathcal I^{r}_{k,i}$ is empty. The score excludes bit $i$ so that its own votes do not directly select the tokens that decide it; otherwise an incorrect bit could reinforce itself. The intervals of different keys may overlap, so a token can be counted for several keys although it carries the signal of at most one. Interval-Vote alternates between the two steps for at most $R$ rounds, as summarized in Algorithm~\ref{alg:segment}.

\section{Chain-VEM: Variational EM Over a Shared Markov Chain}
\label{sec:cross}

The two preliminary decoders of Section~\ref{sec:baselines} each have a distinct strength: EM infers the signal state of each token jointly over all keys, whereas Interval-Vote exploits the persistence of the signal. In this section, we propose Chain-VEM, which combines these two strengths and avoids the hard decisions of both decoders.

This section first models the signal states as a Markov chain shared by all keys and treats the messages as latent variables, which makes the exact E-step intractable. It then derives the variational E-step and the M-step, and closes with the complete Chain-VEM algorithm.

\begin{algorithm}[!t]
\caption{Interval-Vote Decoder for Persistent Signal States}
\label{alg:segment}
\begin{algorithmic}[1]
\REQUIRE votes $\bm Y$; costs $\kappa,\lambda$; maximum number of rounds $R$.
\STATE Initialize $\bm m$.
\FOR{$r=0,1,\ldots,R-1$}
\STATE \emph{Locate:} compute $\mathcal I_{k,i}$ by \eqref{eq:seg-score} and \eqref{eq:seg-intervals}.
\STATE \emph{Decode:} update $\bm m$ by the majority vote \eqref{eq:majority} over $\mathcal I_{k,i}$.
\STATE Terminate if converged.
\ENDFOR
\ENSURE messages $\hat{\bm m}=\bm m$.
\end{algorithmic}
\end{algorithm}

\subsection{Shared Markov Chain for Signal States}
\label{sec:chain}

Neighboring tokens tend to carry the signal of the same key, since each source generates text in segments. Modeling this local persistence allows the votes of neighboring tokens to inform a token's state even when its own votes are weak. We capture this persistence using a hidden Markov model (HMM), which describes hidden states that persist over runs of consecutive observations. Such states include phonemes over speech frames \cite{rabiner1989}, channel states over transmitted symbols \cite{ephraim2002}, and the sources of text segments in watermark attribution \cite{zhou2026BLADE}. The state posteriors of an HMM can be computed exactly in time linear in the sequence length \cite{rabiner1989}.

In multi-key mixed-source text, we model the signal states $z_1,\dots,z_n$ as a Markov chain on $\{0,1,\ldots,K\}$ with a fixed positive initial distribution $\bm\pi^{(1)}$ and transition matrix $\bm P$. Its entries ${[\bm P]_{jk}=\Pr(z_t=k|z_{t-1}=j;\bm\theta)}$ are nonnegative with unit row sums, ${\bm P\bm 1=\bm 1}$, where $\bm 1$ is the all-ones vector. The factor $\Pr(\bm z;\bm\theta)$ in \eqref{eq:lik} then becomes
\begin{equation}
\label{eq:chain-prior}
\Pr(\bm z;\bm\theta)=\pi^{(1)}_{z_1}\prod_{t=2}^n[\bm P]_{z_{t-1}z_t}.
\end{equation}
Each diagonal entry $[\bm P]_{kk}$ is the probability that a token retains the state of the previous token. Diagonal entries close to one thus make each state persist over runs of tokens, whereas the off-diagonal entries allow transitions among keys and unwatermarked parts. Because this single chain is shared by all keys, each token has a single state and can carry the signal of at most one key, unlike the overlapping intervals of Interval-Vote. In place of the mixing proportions $\bm\pi$ of the EM decoder, the matrix $\bm P$ thus describes the signal states. It is unknown and, together with the vote biases, forms the parameter ${\bm\theta=(\bm P,\eta_1,\ldots,\eta_K)}$.

\begin{figure*}[!t]
\normalsize
\begin{align}
&\log p(\bm Y,\bm z,\bm m;\bm\theta)
=\log\Pr(\bm m)+\log\Pr(\bm z;\bm\theta)+\sum_{t=1}^n\log\Pr(\bm Y_t|z_t,\bm m;\bm\theta)\notag\\
&\quad=-KL\log2+\Bigl(\log\pi^{(1)}_{z_1}+\sum_{t=2}^n\log[\bm P]_{z_{t-1}z_t}\Bigr)
+\sum_{t=1}^n\Bigl(-KL\log2+\sum_{k=1}^K\mathbb I\{z_t=k\}\sum_{i=1}^L\log\bigl(1+2\eta_ky_{t,k,i}\tilde m_{k,i}\bigr)\Bigr)\notag\\
&\quad=-KL(n+1)\log2+\sum_{k=0}^K\mathbb I\{z_1=k\}\log\pi^{(1)}_k+\sum_{t=2}^n\sum_{j,k}\mathbb I\{z_{t-1}=j\}\,\mathbb I\{z_t=k\}\log[\bm P]_{jk}\notag\\
&\qquad+\sum_{t=1}^n\sum_{k=1}^K\Bigl(\mathbb I\{z_t=k\}\frac L2\log(1-4\eta_k^2)+\frac{\omega_k}2\sum_{i=1}^Ly_{t,k,i}\,\mathbb I\{z_t=k\}\,\tilde m_{k,i}\Bigr)\label{eq:chain-cdll}\\[6pt]
&\mathbb E_q\bigl[\log p(\bm Y,\bm z,\bm m;\bm\theta)\bigr]
=\sum_{t=2}^n\sum_{j,k}\chi_{t,jk}\log[\bm P]_{jk}+\sum_{t=1}^n\sum_{k=1}^K\Bigl(g_{t,k}\frac L2\log(1-4\eta_k^2)+\frac{\omega_k}2\sum_{i=1}^Ly_{t,k,i}\,\psi_{t,k,i}\Bigr)+\mathrm{const}\label{eq:chain-ecdll}
\end{align}
\hrulefill
\vspace*{4pt}
\end{figure*}

\subsection{MLE with Latent Messages}
\label{sec:chain-vem}

Recall that in the preliminary EM decoder, the messages are treated as unknown parameters. Each iteration can then only update their point estimate, i.e., make a hard decision on every bit, and such a hard decision can reinforce itself (Section~\ref{sec:em-hard}). In Chain-VEM, we instead treat the messages as latent variables, like the signal states. Their distribution maintains a probability for each bit, so that no bit is fixed by a hard decision during the iterations.

With $\bm z$ and $\bm m$ both latent, we estimate the unknown $\bm\theta$ in \eqref{eq:map} by solving the MLE problem
\begin{equation}
\label{eq:chain-ml}
\begin{aligned}
\underset{\bm\theta}{\text{maximize}}\quad
\ell(\bm\theta)&=\log p(\bm Y;\bm\theta)\\
&=\log\sum_{\bm z,\bm m}p(\bm Y,\bm z,\bm m;\bm\theta),
\end{aligned}
\end{equation}
and then decode $\bm m$ using the resulting estimate. Problem \eqref{eq:chain-ml} is an MLE problem with latent variables, which is typically solved by the EM-type algorithms reviewed in Section~\ref{sec:em-vem}. In each iteration of these algorithms, the E-step computes the expectation of the complete-data log-likelihood under a distribution $q(\bm z,\bm m)$ of the latent variables, and the M-step maximizes this expectation over $\bm\theta$. By \eqref{eq:lik}, \eqref{eq:chain-prior} and \eqref{eq:token-lik}, the complete-data log-likelihood takes the form \eqref{eq:chain-cdll}. To simplify the expectation, its final expression moves the bits outside the logarithm using the identity ${\log(1+2\eta_ks)=\frac12\log(1-4\eta_k^2)+\frac12\omega_ks}$ for ${s=y_{t,k,i}\tilde m_{k,i}=\pm1}$, where ${\omega_k=\log\frac{1+2\eta_k}{1-2\eta_k}}$. Taking the expectation under $q$ then gives \eqref{eq:chain-ecdll}, in which the latent variables enter only through the expectations
\begin{align}
g_{t,k}&=\mathbb E_q\bigl[\mathbb I\{z_t=k\}\bigr],\label{eq:estats-g}\\
\chi_{t,jk}&=\mathbb E_q\bigl[\mathbb I\{z_{t-1}=j\}\,\mathbb I\{z_t=k\}\bigr],\label{eq:estats-chi}\\
\psi_{t,k,i}&=\mathbb E_q\bigl[\mathbb I\{z_t=k\}\,\tilde m_{k,i}\bigr].\label{eq:estats-joint}
\end{align}
The E-step therefore reduces to computing these three sets of expectations.

However, classical EM takes $q$ to be the exact posterior $p(\bm z,\bm m|\bm Y;\bm\theta^{r})$, under which the expectations \eqref{eq:estats-g}--\eqref{eq:estats-joint} are intractable. Although $\bm z$ and $\bm m$ are independent a priori, the votes of each token depend on both its state and the messages, so this posterior couples them. Because of this coupling, computing each of these expectations directly requires summing over all $2^{KL}$ messages, a cost exponential in the total message length $KL$.

\subsection{Variational E-Step}
\label{sec:chain-estep}
Variational EM avoids this cost via the mean-field approximation reviewed in Section~\ref{sec:em-vem}. With the two blocks $\bm z$ and $\bm m$, it restricts $q$ to the family $\mathcal Q$ of factorized distributions $q(\bm z,\bm m)=q(\bm z)q(\bm m)$, which ignore the coupling between the state sequence and the messages. By \eqref{eq:mf-1} and \eqref{eq:mf-2}, the factors $q(\bm z)$ and $q(\bm m)$ are updated by
\begin{align}
q(\bm z)&\propto\exp\bigl(\mathbb E_{q(\bm m)}\bigl[\log p(\bm Y,\bm z,\bm m;\bm\theta^{r})\bigr]\bigr),\label{eq:mf-z}\\
q(\bm m)&\propto\exp\bigl(\mathbb E_{q(\bm z)}\bigl[\log p(\bm Y,\bm z,\bm m;\bm\theta^{r})\bigr]\bigr).\label{eq:mf-m}
\end{align}
Each E-step updates $q(\bm z)$ by \eqref{eq:mf-z} and then $q(\bm m)$ by \eqref{eq:mf-m}, once each, and computes the expectations \eqref{eq:estats-g}--\eqref{eq:estats-joint} from the two updated factors. The resulting formulas are derived in Appendices~\sref{app:chain-qz} and~\sref{app:chain-qm}.

\subsubsection{Update of \texorpdfstring{$q(\bm z)$}{q(z)}}
With $q(\bm m)=q_{\bm m}^{r}$ and $\bm\theta^{r}$ fixed, \eqref{eq:mf-z} updates $q(\bm z)$ to
\begin{equation}
\label{eq:qS}
q_{\bm z}^{r}(\bm z)\propto\pi^{(1)}_{z_1}\prod_{t=2}^n[\bm P^{r}]_{z_{t-1}z_t}\prod_{t=1}^n\phi_t^{r}(z_t),
\end{equation}
where $\phi_t^{r}(0)=1$ and, for $k\ge1$,
\begin{equation}
\label{eq:phi}
\phi_t^{r}(k)=\bigl(1-4(\eta_k^{r})^2\bigr)^{L/2}\exp\Bigl(\frac{\omega_k^{r}}2\sum_{i=1}^Ly_{t,k,i}v_{k,i}^{r}\Bigr),
\end{equation}
with $v_{k,i}^{r}=2q_{\bm m}^{r}(m_{k,i}=1)-1$ denoting the expected signed bit under $q_{\bm m}^{r}$.

\subsubsection{Update of \texorpdfstring{$q(\bm m)$}{q(m)}}
With $q(\bm z)=q_{\bm z}^{r}$ and $\bm\theta^{r}$ fixed, \eqref{eq:mf-m} updates $q(\bm m)$ to
\begin{equation}
\label{eq:soft-bit}
q_{\bm m}^{r+1}(\bm m)\propto\prod_{k=1}^K\prod_{i=1}^L\exp\bigl(\tfrac12\omega_k^{r}w_{k,i}^{r}\tilde m_{k,i}\bigr),
\end{equation}
where $w_{k,i}^{r}=\sum_{t=1}^nq_{\bm z}^{r}(z_t=k)\,y_{t,k,i}$ are the weighted votes. Each bit thus has $q_{\bm m}^{r+1}(m_{k,i}=1)=\sigma(\omega_k^{r}w_{k,i}^{r})$, where $\sigma(x)=1/(1+e^{-x})$ is the logistic function.

\subsubsection{Computing the Expectations}
After the two updates, the expectations \eqref{eq:estats-g}--\eqref{eq:estats-joint} under $q_{\bm z}^{r}$ and $q_{\bm m}^{r+1}$ are
\begin{align}
g_{t,k}^{r}&=q_{\bm z}^{r}(z_t=k),\label{eq:g-r}\\
\chi_{t,jk}^{r}&=q_{\bm z}^{r}(z_{t-1}=j,z_t=k),\label{eq:chi-r}\\
\psi_{t,k,i}^{r}&=g_{t,k}^{r}\,v_{k,i}^{r+1}.\label{eq:factorize}
\end{align}
The forward--backward algorithm for HMMs \cite{rabiner1989} computes the state marginals \eqref{eq:g-r} and the pairwise marginals \eqref{eq:chi-r} exactly, as in the structured variational approximation of factorial HMMs \cite{ghahramani1997}. Equation~\eqref{eq:factorize} holds because the mean-field approximation treats the state sequence and the messages as independent.

\subsection{M-Step}
\label{sec:chain-mstep}
The M-step maximizes the expected complete-data log-likelihood \eqref{eq:chain-ecdll} over $\bm\theta$. We collect the sums over the tokens in \eqref{eq:chain-ecdll} into $\hat n^{r}_{jk}=\sum_{t=2}^n\chi^{r}_{t,jk}$, $\hat n^{r}_k=\sum_{t=1}^ng^{r}_{t,k}$ and $\mu^{r}_k=\sum_{t=1}^n\sum_{i=1}^Ly_{t,k,i}\psi^{r}_{t,k,i}$, and substitute ${\omega_k=\log\frac{1+2\eta_k}{1-2\eta_k}}$ to make the dependence on $\eta_k$ explicit. Up to an additive constant, \eqref{eq:chain-ecdll} then becomes the objective of the problem
\begin{align}
\underset{\bm P,\,\eta_1,\ldots,\eta_K}{\text{maximize}}\quad
&\sum_{j,k}\hat n^{r}_{jk}\log[\bm P]_{jk}\notag\\
&+\sum_{k=1}^K\Bigl(\frac L2\hat n^{r}_k\log(1-4\eta_k^2)+\frac{\mu^{r}_k}2\log\frac{1+2\eta_k}{1-2\eta_k}\Bigr)\notag\\
\text{subject to}\quad
&\bm P\bm 1=\bm 1,\quad\bm P\ge\bm 0.\label{eq:mstep-problem}
\end{align}
The objective and the constraints of \eqref{eq:mstep-problem} separate into one block for $\bm P$ and one for each $\eta_k$, so the M-step maximizes each block independently. The maximizer of each block has a closed form, derived in Appendix~\sref{app:chain-param}.

\subsubsection{Update of \texorpdfstring{$\bm P$}{P}}
Maximizing the first sum in \eqref{eq:mstep-problem} row by row subject to the unit row-sum constraints gives
\begin{equation}
\label{eq:T-update}
[\bm P^{r+1}]_{jk}=\frac{\hat n_{jk}^{r}}{\sum_{k'}\hat n_{jk'}^{r}}.
\end{equation}

\subsubsection{Update of \texorpdfstring{$\eta_k$}{eta\_k}}
Setting the derivative of the $k$th term of the second sum in \eqref{eq:mstep-problem} to zero gives
\begin{equation}
\label{eq:eta-update}
\eta_k^{r+1}=\frac{\mu_k^{r}}{2L\hat n_k^{r}},
\end{equation}
which lies in $[0,\frac12)$ and is the unique maximizer.

\begin{remark}
\label{rem:boundary}
As is standard for HMMs, we keep the estimates away from the boundaries of their ranges. We add a pseudo-count $\epsilon>0$ to each $\hat n_{jk}^{r}$, which corresponds to a Dirichlet prior on the rows of $\bm P$ \cite{gauvain1994}. Each bias is restricted to an interval $[\eta_{\min},\eta_{\max}]\subset(0,\frac12)$, as with the parameter floors of \cite[Sec.~V-D]{rabiner1989}. The updates then become
\begin{align}
[\bm P^{r+1}]_{jk}&=\frac{\hat n_{jk}^{r}+\epsilon}{\sum_{k'}\hat n_{jk'}^{r}+(K+1)\epsilon},\label{eq:T-update-safe}\\
\eta_k^{r+1}&=\min\Bigl\{\max\Bigl\{\frac{\mu_k^{r}}{2L\hat n_k^{r}},\eta_{\min}\Bigr\},\eta_{\max}\Bigr\}.\label{eq:eta-update-safe}
\end{align}
The ELBO plus the log-prior still does not decrease, because \eqref{eq:T-update-safe} maximizes the first sum in \eqref{eq:mstep-problem} plus the log-prior $\epsilon\sum_{j,k}\log[\bm P]_{jk}$ and \eqref{eq:eta-update-safe} maximizes the strictly concave $k$th term over this interval.
\end{remark}

\subsection{The Overall Chain-VEM Algorithm}
\label{sec:complexity}

Chain-VEM alternates between the E-step and the M-step, starting from the Full-Vote messages, as summarized in Algorithm~\ref{alg:cross}. The variational E-step requires $O(n[(K+1)^2+KL])$ operations, whereas the exact E-step of classical EM sums over all $2^{KL}$ messages. The iterations approximately solve the MLE problem \eqref{eq:chain-ml}, which estimates only $\bm\theta$. Chain-VEM then outputs the messages that maximize the final $q(\bm m)$, i.e., the more probable value of each bit, since $q(\bm m)$ factorizes over the bits by \eqref{eq:soft-bit}. This factor $q(\bm m)$ approximates the message posterior maximized by \eqref{eq:map}, evaluated at the estimated $\bm\theta$.

\begin{algorithm}[!t]
\caption{Chain-VEM Decoder for Markov Signal States}
\label{alg:cross}
\begin{algorithmic}[1]
\REQUIRE votes $\bm Y$; initial distribution $\bm\pi^{(1)}$; maximum number of iterations $I$.
\STATE Initialize $\bm\theta$ and $q(\bm m)$.
\FOR{$r=0,1,\ldots,I-1$}
\STATE \emph{E-step:} update $q(\bm z)$ by \eqref{eq:qS} and $q(\bm m)$ by \eqref{eq:soft-bit}.
\STATE \emph{M-step:} update $\bm\theta$ by \mbox{\eqref{eq:T-update}--\eqref{eq:eta-update}}, or by \mbox{\eqref{eq:T-update-safe}--\eqref{eq:eta-update-safe}}.
\STATE Terminate if converged.
\ENDFOR
\ENSURE messages $\hat m_{k,i}=\mathbb I\{q_{\bm m}(m_{k,i}=1)>\frac12\}$.
\end{algorithmic}
\end{algorithm}

If $\bm P$ is restricted to $\bm 1\bm\pi^\top$ and $\bm\pi^{(1)}$ to $\bm\pi$ for a probability vector $\bm\pi$, then \eqref{eq:chain-prior} becomes $\Pr(\bm z;\bm\theta)=\prod_{t=1}^n\pi_{z_t}$, as in the EM decoder. In this case, Chain-VEM reduces to VEM, the variational EM decoder for this i.i.d.\ mixture. If, in addition, $q(\bm m)$ is restricted to point masses, so that the bit decisions are hard, VEM reduces to the EM decoder of Section~\ref{sec:em-hard} (see Appendix~\sref{app:chain-reduce}).

\section{Theoretical Analysis}
\label{sec:theory}

This section first proves the convergence of Chain-VEM. It then turns to the gap that Chain-VEM aims to narrow, between Full-Vote, which does not locate the signal tokens, and the Oracle, which knows them. We quantify this gap through a bit error bound and a sufficient text length.

\subsection{Convergence}
\label{sec:convergence}

In each iteration, Chain-VEM updates $q(\bm z)$, $q(\bm m)$ and $\bm\theta$ once each, and each update maximizes the ELBO over its own block with the other two fixed. Chain-VEM is thus a block coordinate ascent method for the problem
\begin{equation}
\label{eq:vem-problem}
\underset{q\in\mathcal Q,\,\bm\theta}{\text{maximize}}\quad\mathcal F(q,\bm\theta).
\end{equation}

\begin{proposition}
\label{prop:convergence}
With the updates \eqref{eq:T-update} and \eqref{eq:eta-update}, the ELBO values of Algorithm~\ref{alg:cross} converge monotonically. Moreover, every limit point of its iterates $(q,\bm\theta)$ at which $\bm P$ is positive and every $\eta_k<\frac12$ is a stationary point of \eqref{eq:vem-problem}.
\end{proposition}
\begin{IEEEproof}
Each update is then the unique maximizer of the ELBO over its block, so the argument for block coordinate ascent in \cite[Prop.~2.7.1]{bertsekas1999} applies; see Appendix~\sref{app:prop1-exact}.
\end{IEEEproof}

The two conditions on the limit point exclude only the boundary of the parameter range, i.e., a zero transition probability or a bias equal to $\frac12$. Every iterate satisfies both conditions if Chain-VEM starts from a positive $\bm\pi^{(1)}$, positive transition probabilities and biases below $\frac12$ (see Appendix~\sref{app:chain-param}). With the updates \eqref{eq:T-update-safe} and \eqref{eq:eta-update-safe} of Remark~\ref{rem:boundary}, every limit point satisfies both conditions as well (see Appendix~\sref{app:prop1-safe}). Proposition~\ref{prop:convergence} then holds for the ELBO plus the log-prior $\epsilon\sum_{j,k}\log[\bm P]_{jk}$, with each bias restricted to $[\eta_{\min},\eta_{\max}]$.

\subsection{Bit Error of Weighted Votes}
\label{sec:finite-joint}

We next bound the bit error of a decoder in terms of how well it locates the signal tokens. Full-Vote and the Oracle both decide bit $i$ of key $k$ from a weighted vote
\begin{equation}
\label{eq:weighted-vote}
w_{k,i}=\sum_{t=1}^ng_{t,k}\,y_{t,k,i},
\end{equation}
setting $\hat m_{k,i}=1$ if $w_{k,i}>0$ and $\hat m_{k,i}=0$ otherwise. Full-Vote assigns every token weight $g_{t,k}=1$, whereas the Oracle assigns nonzero weight only to the signal tokens of key $k$, i.e., $g_{t,k}={\mathbb I\{z_t=k\}}$. The bound below holds for general weights $\bm g_k=(g_{1,k},\ldots,g_{n,k})\in[0,1]^n$.

\begin{proposition}
\label{prop:neff}
If, given $(\bm z,\bm m)$, the weights $\bm g_k$ are independent of the votes $y_{1,k,i},\ldots,y_{n,k,i}$ on bit $i$ of key $k$, then
\begin{equation}
\label{eq:neff-bound}
\Pr(\hat m_{k,i}\ne m_{k,i}|\bm z,\bm m,\bm g_k)\le e^{-2\eta_k^2N_k},
\end{equation}
where
\begin{equation}
\label{eq:neff}
N_k=\frac{\bigl(\sum_{t:\,z_t=k}g_{t,k}\bigr)^2}{\sum_tg_{t,k}^2},
\end{equation}
with $N_k=0$ if all weights are zero.
\end{proposition}
\begin{IEEEproof}
See Appendix~\sref{app:prop2}.
\end{IEEEproof}

For the Oracle, $N_k$ equals the number $n_k$ of signal tokens of key $k$, and \eqref{eq:neff-bound} becomes $e^{-2\eta_k^2n_k}$, the bound of Lemma~\ref{lem:majority}. For Full-Vote, $N_k=n_k^2/n$, i.e., the vote effectively counts only a fraction $n_k/n$ of the signal tokens. In general, $N_k$ takes the place of $n_k$ in this bound and is thus an effective number of signal tokens. It never exceeds $n_k$ by the Cauchy--Schwarz inequality, and it decreases when tokens without the signal of key $k$ receive positive weight (since their votes are fair) or when the signal tokens receive unequal weights.

Chain-VEM decides each bit by the same weighted vote \eqref{eq:weighted-vote}, using its state marginals as weights. Because these marginals are estimated from all votes, including those on the bit being decided, they do not strictly satisfy the condition of Proposition~\ref{prop:neff}, and \eqref{eq:neff-bound} does not bound the error of Chain-VEM. Proposition~\ref{prop:neff} instead quantifies the gap that Chain-VEM aims to narrow. From Full-Vote to the Oracle, the exponent of \eqref{eq:neff-bound} increases by a factor of $n/n_k$.

\subsection{Sufficient Text Length}
\label{sec:benchmarks}
\label{sec:budget}

We finally derive a text length that suffices to recover a message and show how it scales with the number $K$ of keys and the message length $L$. For simplicity, let every key have the same number $n_k=(1-\pi_0)n/K$ of signal tokens, where $\pi_0$ is the proportion of tokens carrying no signal. Let $\gamma_k=N_k/n_k$ be the fraction of the signal tokens of key $k$ that the weighted votes effectively count.

\begin{theorem}
\label{thm:length}
Let the weights $\bm g_k$ satisfy the condition of Proposition~\ref{prop:neff} for every bit of key $k$. Then, for every $0<\alpha<1$ and given $(\bm z,\bm m,\bm g_k)$, the weighted votes decide all $L$ bits of key $k$ correctly with probability at least $1-\alpha$ if
\begin{equation}
\label{eq:length}
n\ge\frac{K\log(L/\alpha)}{2\eta_k^2(1-\pi_0)\,\gamma_k}.
\end{equation}
\end{theorem}
\begin{IEEEproof}
By Proposition~\ref{prop:neff} and the union bound over the $L$ bits, at least one bit of key $k$ is decided incorrectly with probability at most $Le^{-2\eta_k^2\gamma_kn_k}$, which is at most $\alpha$ under \eqref{eq:length}.
\end{IEEEproof}

For a given $\gamma_k$ and vote bias $\eta_k$, the sufficient length \eqref{eq:length} grows linearly in $K$ but only logarithmically in $L$. The $L$ bits of a key share its signal tokens, whereas each additional key leaves every key a smaller share of the tokens. A text can therefore carry long messages from a few keys much more easily than short messages from many keys. By the union bound over the keys, for all $K$ messages to be recovered with probability at least $1-\alpha$ given $(\bm z,\bm m)$, it suffices that \eqref{eq:length}, with $\log(KL/\alpha)$ in place of $\log(L/\alpha)$, hold for every key and every value of its weights.

The Oracle has $\gamma_k=1$, whereas Full-Vote has $\gamma_k=n_k/n=(1-\pi_0)/K$, so the sufficient length of Full-Vote grows quadratically in $K$. In terms of text length, the gap that Chain-VEM aims to narrow is thus a factor of $K/(1-\pi_0)$ between the two sufficient lengths, which grows with the number of keys.

\section{Numerical Experiments}
\label{sec:experiments}

We evaluate the decoders on synthetic texts and on LLM-generated rewrites. On the synthetic texts, we examine how the decoders converge and exploit the token order, and then vary the text length, the message length and the number of keys. On the rewrites, which carry four keys, we vary the segment length, the generation temperature and the generator model.

\subsection{Experimental Setup}
\label{sec:protocol}

The synthetic texts follow the mixed-key vote model \eqref{eq:vote-model}, with every token of a key carrying its signal. In the base scenario, a text has $K=3$ keys with $256$ tokens each and $85$ unwatermarked tokens, i.e., $10\%$ of the text ($n=853$). Every message has $L=32$ bits, and every key has vote bias $\eta=0.093$, measured on pilot texts generated by Qwen2.5-0.5B-Instruct \cite{qwen2025} with $\delta=0.75$ and temperature $0.8$. The tokens of each source are partitioned into chunks, with each pair of consecutive tokens from a source remaining in the same chunk with probability $\rho$ (called the segment persistence). The chunks from all sources are arranged in a uniformly random order, and adjacent chunks from the same source merge into a single segment. The state sequences are thus not drawn from a Markov chain. The base value $\rho=0.9$ gives segments of about $14$ tokens per key. Unless stated otherwise, each experiment varies one parameter of the base scenario and keeps $10\%$ of the tokens unwatermarked. Each condition is evaluated over $400$ texts.

We compare Chain-VEM (Section~\ref{sec:cross}) with four baselines: Full-Vote \eqref{eq:fullvote}, EM and Interval-Vote (Section~\ref{sec:baselines}), and VEM (Section~\ref{sec:complexity}). The Oracle of Section~\ref{sec:fullvote} knows the signal states and thus cannot be implemented in practice. It appears in the figures as the upper reference and is excluded from all comparisons. VEM is Chain-VEM with i.i.d.\ signal states in place of the chain, so the gap between them shows the contribution of the chain. The results also include an ablation, Chain-EM, i.e., Chain-VEM with $q(\bm m)$ restricted to point masses, so that its bit updates follow \eqref{eq:mstep-m} with the state marginals of the chain. The gap between Chain-EM and Chain-VEM shows the contribution of the distribution $q(\bm m)$.

Interval-Vote, EM, VEM, Chain-EM and Chain-VEM all start from the Full-Vote messages and run for $20$ iterations (or rounds for Interval-Vote, i.e., $I=R=20$) with no stopping criterion. Interval-Vote uses $(\kappa,\lambda)=(0.09,0.5)$, selected on $200$ development texts of the base scenario. EM, VEM, Chain-EM and Chain-VEM restrict the biases to $[\eta_{\min},\eta_{\max}]=[0.01,0.3]$ as in \eqref{eq:eta-update-safe}, and Chain-EM and Chain-VEM use the pseudo-count $\epsilon=10^{-3}$ in \eqref{eq:T-update-safe}. The initial values are $\eta_k=0.08$, the state distribution $(0.05,0.95/K,\ldots,0.95/K)$ for $\bm\pi^{(1)}$ and for the initial $\bm\pi$, a transition matrix with diagonal entries $0.9$ and off-diagonal entries $0.1/K$, and ${q(m_{k,i}=1)=\frac12+\frac12\tanh\bigl(\frac1{32}\sum_ty_{t,k,i}\bigr)}$ for VEM and Chain-VEM. The diagonal entry $0.9$ and the scale $32$ were selected on the same development texts, and all settings are held fixed across all conditions. All decoders are given the set of present keys. The remaining settings and the generated rewrites are provided in the code and data released with this paper.\footnote{Available at \url{https://github.com/RuiHKUST/chain-vem}.}

We report the message accuracy, i.e., the fraction of keys whose message is recovered exactly, and, in Figs.~\ref{fig:iterations} and~\ref{fig:persistence}, the bit error rate. The message accuracy \cite{binomial,arcmark} is also called match rate \cite{qu2025rsbh,weavemark} or success rate \cite{wang2024ctwl,jiang2024credid}, and is analogous to one minus the per-user error probability of massive random access \cite{polyanskiy2017}. It evaluates each key independently, since a recovered message is useful to the verifier even when another key in the same text fails. The gain of Chain-VEM is defined as its message accuracy minus that of the strongest of the four baselines, measured in percentage points. The shaded bands in Figs.~\ref{fig:persistence}--\ref{fig:temperature} are $95\%$ bootstrap confidence intervals over texts.

\subsection{Convergence and Effect of Segment Persistence}
\label{sec:exp-behavior}

\subsubsection{Iterations}
\begin{figure}[!t]
\centering
\includegraphics{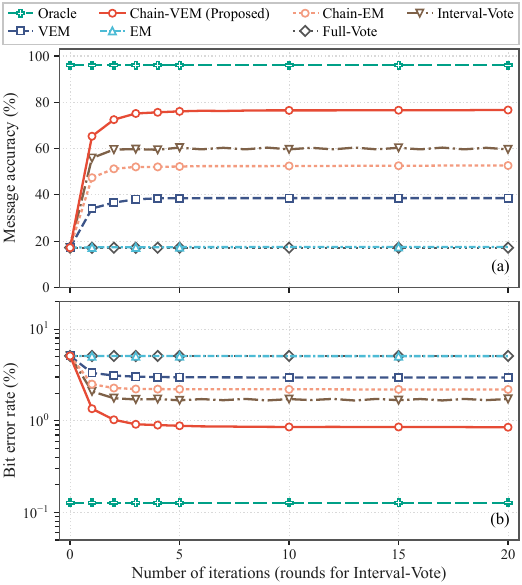}
\caption{Message accuracy (a) and bit error rate (b) versus the number of iterations, or rounds for Interval-Vote ($\rho=0.75$).}
\label{fig:iterations}
\end{figure}

\nopagebreak
Fig.~\ref{fig:iterations} shows the message accuracy and bit error rate versus the number of iterations (or rounds for Interval-Vote) in the base scenario, except with $\rho=0.75$. Chain-VEM achieves the highest message accuracy from the first iteration onward. It reaches $65.3\%$ after one iteration and nearly converges within four iterations at $75.7\%$, reaching $76.7\%$ after all $20$, compared with $59.7\%$ for Interval-Vote and $38.6\%$ for VEM. The bit error rate of Chain-VEM falls from $5.1\%$ to $0.85\%$, about half that of Interval-Vote. EM remains close to the accuracy of Full-Vote. With hard bit decisions, a vote that agrees with the current bit estimate increases the weight of its own token, so an incorrect Full-Vote bit reinforces itself. VEM and Chain-VEM instead maintain a probability for each bit, and a bit whose probability is near $\frac12$ hardly affects the weights.

\subsubsection{Segment Persistence}
\begin{figure}[!t]
\centering
\includegraphics{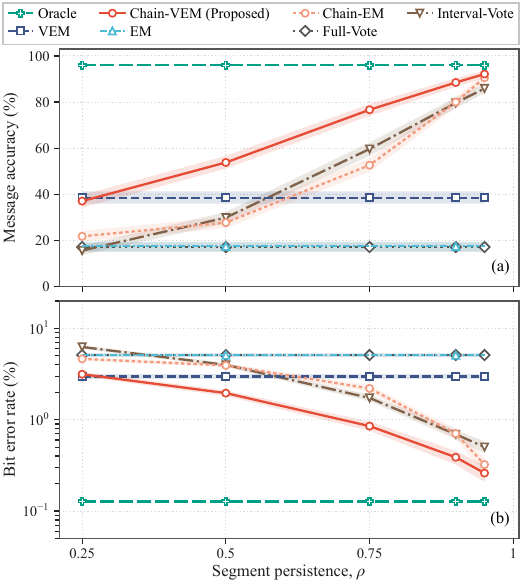}
\caption{Message accuracy (a) and bit error rate (b) versus segment persistence $\rho$ ($K=3$, $n=853$).}
\label{fig:persistence}
\end{figure}

Fig.~\ref{fig:persistence} shows the effect of varying $\rho$, which changes only the order of the tokens: every text retains its sources, messages and votes. Full-Vote, EM, VEM and the Oracle ignore the token order and therefore remain unchanged, whereas Interval-Vote, Chain-EM and Chain-VEM improve as the segments lengthen. From $\rho=0.5$ onward, Chain-VEM achieves the highest message accuracy, with gains between $6.3$ and $17.0$ points. At $\rho=0.95$, it reaches $92.2\%$ with a bit error rate of $0.26\%$, compared with $96.0\%$ and $0.13\%$ for the Oracle. At $\rho=0.25$, where a segment has fewer than two tokens on average, the chain has little persistence to exploit, and Chain-VEM is close to VEM. Interval-Vote counts a token only if it lies in a selected interval and requires long segments, whereas Chain-VEM weights every token by the state marginals of the chain. Chain-EM trails Chain-VEM by $8.5$ to $26.1$ points for $\rho\le0.9$ and by $1.6$ points at $\rho=0.95$: the distribution $q(\bm m)$ matters less when the segments are long.

\subsection{Effect of the Problem Dimensions}
\label{sec:exp-evidence}

\subsubsection{Text Length}
\begin{figure}[!t]
\centering
\includegraphics{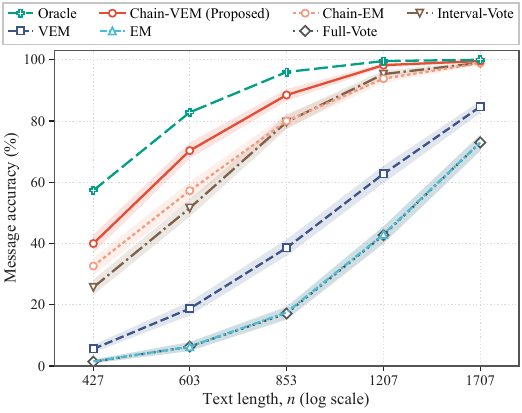}
\caption{Message accuracy versus text length $n$ ($K=3$, $\rho=0.9$).}
\label{fig:length}
\end{figure}

\nopagebreak
Fig.~\ref{fig:length} shows the effect of varying the text length from $n=427$ to $n=1707$ ($128$ to $512$ tokens per key). Chain-VEM achieves the highest message accuracy at every length. Its gain is largest at $n=603$ ($18.8$ points), where it attains $70.3\%$, compared with $51.6\%$ for Interval-Vote and $82.8\%$ for the Oracle. As the text lengthens, the decoders that exploit the token order approach the Oracle, and Chain-VEM comes within $1.3$ points of the Oracle at $n=1207$.

\subsubsection{Message Length}
\begin{figure}[!t]
\centering
\includegraphics{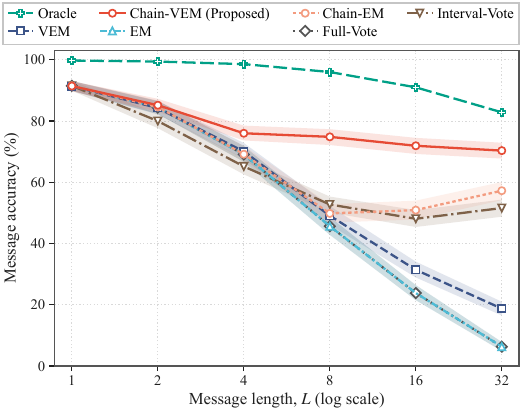}
\caption{Message accuracy versus message length $L$ ($K=3$, $n=603$).}
\label{fig:bits}
\end{figure}

Fig.~\ref{fig:bits} shows the effect of varying the message length by decoding the first $L$ bits of every message on texts with $181$ tokens per key ($n=603$), keeping the vote bias constant across $L$. With one or two bits, a token carries little evidence of its key, and Chain-VEM matches Full-Vote. For $L=1$, the score \eqref{eq:seg-score} has no other bits to use, and Interval-Vote scores each token by the bit itself. From $L=4$ onward, Chain-VEM achieves the highest message accuracy, with a gain of $23.8$ points at $L=16$. As $L$ increases from $4$ to $32$, Full-Vote drops from $69.1\%$ to $6.3\%$ and VEM from $70.1\%$ to $18.8\%$, whereas Chain-VEM remains between $70.3\%$ and $76.0\%$. A longer message must be recovered without a single bit error, but it also gives every token more votes that reveal its key, and Chain-VEM combines this evidence along the chain.

\subsubsection{Number of Keys}
\begin{figure}[!t]
\centering
\includegraphics{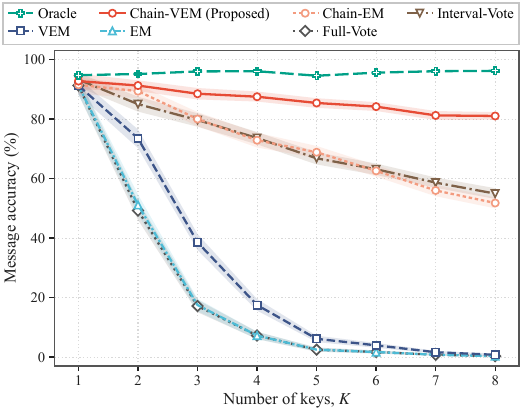}
\caption{Message accuracy versus number of keys $K$ ($256$ tokens per key, $L=32$).}
\label{fig:keys}
\end{figure}

Fig.~\ref{fig:keys} shows the effect of varying the number of keys with $256$ tokens per key. The Oracle then sees the same number of signal tokens per key at every $K$ and remains between $94.6\%$ and $96.2\%$. With one key, Chain-VEM and the four baselines are within two points of each other. From $K=2$ onward, Chain-VEM achieves the highest message accuracy, and its gain grows from $6.3$ points at $K=2$ to $26.1$ points at $K=8$. As $K$ increases from $2$ to $8$, Chain-VEM remains between $81.0\%$ and $91.3\%$, whereas Interval-Vote drops from $85.0\%$ to $54.9\%$, and VEM and Full-Vote fall below $1\%$. Each additional key leaves every key a smaller share of the tokens. A decoder that does not locate the signal tokens of a key is then overwhelmed by the votes of the other tokens, whereas Chain-VEM locates them from their segments.

\subsection{Results on LLM-Generated Rewrites}
\label{sec:exp-generator}

We next evaluate the decoders on texts generated by LLMs, where the mixed-key vote model is not imposed. An LLM generates a $700$-token essay under key 1 on one of $80$ topics. After every run of about $S$ tokens of key 1, the same LLM replaces the next $S$ tokens with $S$ tokens generated under key 2, 3 or 4 in turn, continuing the current text, where $S$ denotes the segment length. All keys embed $32$-bit messages by \eqref{eq:embed} with $\delta=0.75$, a context window of two tokens and top-$100$ sampling. As in \cite{fernandez2023three}, a token casts no vote under a key, i.e., $y_{t,k,i}=0$ for every bit $i$, if its context window is incomplete or if the same context and token have occurred earlier in the text. For such a token, $\phi_t^{r}(k)=1$ in \eqref{eq:phi}, as its votes under key $k$ are equally likely in every signal state by \eqref{eq:token-lik}, and the token is excluded from $\hat n_k^{r}$ in the bias updates \eqref{eq:mstep-pi}, \eqref{eq:eta-update} and \eqref{eq:eta-update-safe}. The Oracle takes the signal states from the generation record: a token that casts a vote carries the signal of its key unless a token in its context window has been replaced since it was generated. Each condition is evaluated over $80$ texts, one per topic.

\subsubsection{Segment Length}
\begin{figure}[!t]
\centering
\includegraphics{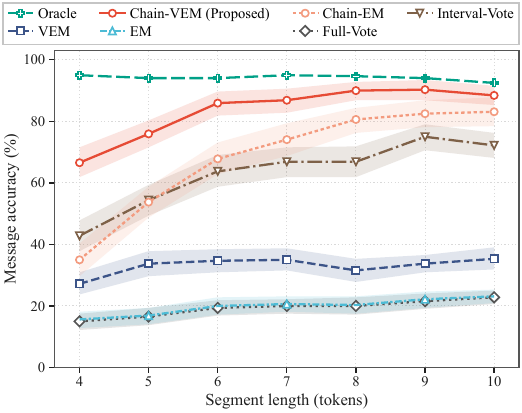}
\caption{Message accuracy versus segment length $S$ (Qwen2.5-0.5B-Instruct, temperature $1.0$, four keys).}
\label{fig:segments}
\end{figure}

Fig.~\ref{fig:segments} shows the effect of varying the segment length from $S=4$ to $10$ tokens using Qwen2.5-0.5B-Instruct \cite{qwen2025} at temperature $1.0$. Chain-VEM achieves the highest message accuracy at every segment length, with gains between $15.3$ and $23.8$ points. The gain is at least $20$ points for segments of up to $8$ tokens and about $16$ points for longer ones, which Interval-Vote locates more easily.

\subsubsection{Generation Temperature}
\begin{figure}[!t]
\centering
\includegraphics{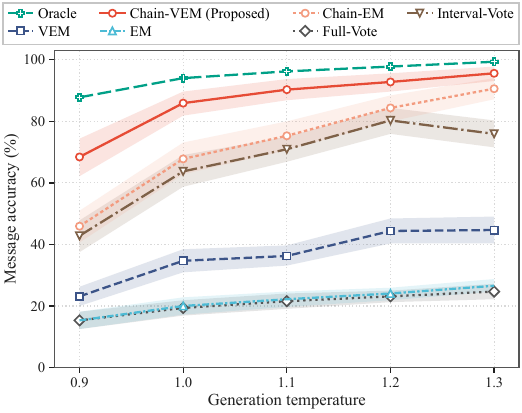}
\caption{Message accuracy versus generation temperature (Qwen2.5-0.5B-Instruct, four keys, $S=6$).}
\label{fig:temperature}
\end{figure}

Fig.~\ref{fig:temperature} shows the effect of varying the temperature of Qwen2.5-0.5B-Instruct from $0.9$ to $1.3$ with $S=6$. The gain of Chain-VEM ranges from $12.5$ to $25.6$ points, and its accuracy increases from $68.4\%$ at temperature $0.9$ to $95.6\%$ at $1.3$. A higher temperature flattens the next-token distribution, which allows the watermark to shift more token choices.

\subsubsection{Generator Model}
\begin{figure}[!t]
\centering
\includegraphics{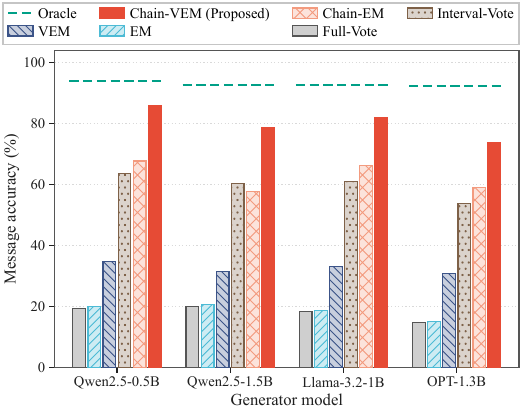}
\caption{Message accuracy for four generator models (temperature $1.0$, four keys, $S=6$).}
\label{fig:models}
\end{figure}

Fig.~\ref{fig:models} compares four generator models at $S=6$ and temperature $1.0$: Qwen2.5-0.5B-Instruct, Qwen2.5-1.5B-Instruct, Llama-3.2-1B \cite{meta2024llama32} and OPT-1.3B \cite{zhang2022}. The gain of Chain-VEM ranges from $18.4$ to $22.2$ points, with message accuracies between $73.8\%$ and $85.9\%$. The gain thus holds across both instruction-tuned and base models.

\section{Conclusion}
\label{sec:conclusion}

We have formulated multi-key multi-bit watermark recovery from mixed-source text as MAP decoding of all messages. For this problem, we have developed two preliminary decoders: an EM algorithm for i.i.d.\ signal states, and Interval-Vote, which locates the contiguous segments of each key. The proposed Chain-VEM decoder combines their strengths by modeling the signal states as a single Markov chain shared by all keys and jointly inferring them with the messages without intermediate hard bit decisions. Our analysis proves the convergence of Chain-VEM and quantifies the gap between ignoring and knowing the signal states through a bit error bound and a sufficient text length. In experiments on synthetic texts and LLM-generated rewrites, Chain-VEM recovers more messages than the baseline methods, and on synthetic texts its advantage grows with the number of keys.

\appendices
\section{Proof of Lemma~\mref{lem:majority}}
\label{app:lemma}

Under the single-key vote model \meq{eq:vote-single}, given $\bm m$, the votes $y_{t,i}$ are independent with $\Pr(y_{t,i}=\tilde m_i)=\frac12+\eta$. The log-likelihood ratio of $m_i=1$ against $m_i=0$ is therefore
\begin{equation}
\label{eq:llr}
\sum_{t=1}^ny_{t,i}\log\frac{\frac12+\eta}{\frac12-\eta}=\log\frac{1+2\eta}{1-2\eta}\sum_{t=1}^ny_{t,i},
\end{equation}
with a coefficient that is positive for every $\eta\in(0,\frac12)$. Under the uniform prior, the MAP decision for bit $i$ is therefore $1$ when the sum is positive and $0$ when it is negative, regardless of $\eta$; in a tie, both values have posterior probability $\frac12$, so deciding $0$ is also a MAP decision. The likelihood factorizes over the bits and the prior is uniform, so the posterior of $\bm m$ is a product over the bits, and the bitwise MAP decisions jointly maximize it.

For the bit error, let $a$ be the number of votes on bit $i$ that agree with $m_i$, which follows $\operatorname{Bin}(n,\frac12+\eta)$. If $m_i=1$, the decision errs when $a\le n/2$; if $m_i=0$, it errs when $a<n/2$, because ties are broken in favor of $0$. Averaging over the two equally likely values of $m_i$ gives
\begin{equation}
\label{eq:qn}
\xi_n=\Pr\bigl(a<\tfrac n2\bigr)+\tfrac12\Pr\bigl(a=\tfrac n2\bigr),
\end{equation}
which does not depend on $i$ and equals $\frac12$ for $n=0$ because the empty sum always yields $0$. Finally, for $n\ge1$, $\xi_n\le\Pr(a\le\frac n2)=\Pr\bigl(\frac{n-a}n-(\frac12-\eta)\ge\eta\bigr)$, where $n-a$ counts the votes that disagree with the bit and has mean $n(\frac12-\eta)$, so Hoeffding's inequality \cite[Th.~1]{hoeffding1963} with deviation $\eta$ gives $\xi_n\le e^{-2n\eta^2}$; for $n=0$, the bound is one.

\section{Mean-Field Updates}
\label{app:meanfield}

The mean-field family $\mathcal Q$ of Section~\mref{sec:em-vem} consists of the distributions under which blocks of latent variables are independent, whereas the variables within a block may remain dependent. Such a distribution is a product of factors, one for each block, and it is fitted one factor at a time. For two blocks, the factor updates are \meq{eq:mf-1} and \meq{eq:mf-2}; with more blocks, the expectation is taken with respect to all other factors \cite[eq.~(10.9)]{bishop2006}. The update \meq{eq:mf-1} is the unique maximizer of the ELBO $\mathcal F$ of \meq{eq:lower-bound} over the first factor with $q_2$ fixed, and \meq{eq:mf-2} holds analogously for the second factor. Indeed, the entropy of a product is the sum of the entropies of its factors, so for every distribution $q_1'$ of $\bm h_1$,
\begin{equation}
\label{eq:mf-kl}
\mathcal F(q_1'q_2,\bm\theta^{r})=-D\bigl(q_1'\,\Vert\,q_1\bigr)+\mathrm{const},
\end{equation}
where $q_1$ is given by \meq{eq:mf-1} and the constant does not depend on $q_1'$; the divergence is nonnegative and vanishes only at $q_1'=q_1$. Cycling through the factors solves the E-step \meq{eq:em-e} over $\mathcal Q$ approximately. If the factor updates of each E-step start from the previous $q$, the ELBO remains nondecreasing even if each factor is updated only once before each M-step.

\section{Derivation of the EM Updates in Section~\mref{sec:em-hard}}
\label{app:em}

In the i.i.d.\ mixture, the complete-data log-likelihood is
\begin{equation}
\label{eq:em-cdll}
\begin{aligned}
&\log p(\bm Y,\bm z;\bm m,\bm\theta)=\sum_{t=1}^n\sum_{k=0}^K\mathbb I\{z_t=k\}\log\pi_k\\
&\quad+\sum_{t=1}^n\sum_{k=0}^K\mathbb I\{z_t=k\}\log\Pr(\bm Y_t|z_t=k;\bm m,\bm\theta).
\end{aligned}
\end{equation}
The posterior of $\bm z$ at $(\bm m^{r},\bm\theta^{r})$ factorizes over the tokens, and that of token $t$ is \meq{eq:estep}, so the E-step replaces each indicator by $g^{r}_{t,k}$, which is positive when $\bm\pi^{r}$ is positive and every $\eta^{r}_k<\frac12$. By \meq{eq:token-lik}, $2^{KL}\Pr(\bm Y_t|z_t=0;\bm m,\bm\theta)=1$ and, for $k\ge1$,
\begin{equation}
\label{eq:em-emission}
2^{KL}\Pr(\bm Y_t|z_t=k;\bm m,\bm\theta)=\prod_{i=1}^L\bigl(1+2\eta_ky_{t,k,i}\tilde m_{k,i}\bigr).
\end{equation}
For $0\le\eta<\frac12$, $\omega=\log\frac{1+2\eta}{1-2\eta}$ and $s=\pm1$,
\begin{equation}
\label{eq:log-identity}
\log(1+2\eta s)=\tfrac12\log(1-4\eta^2)+\tfrac{\omega}{2}s.
\end{equation}
Let $q^{r}$ be the posterior of $\bm z$ given by \meq{eq:estep}, with $\hat n^{r}_k$ and $w^{r}_{k,i}$ as in \meq{eq:estat} and $\omega_k=\log\frac{1+2\eta_k}{1-2\eta_k}$. Substituting \eqref{eq:em-emission} and \eqref{eq:log-identity}, with $s=y_{t,k,i}\tilde m_{k,i}$, into the expectation of \eqref{eq:em-cdll} gives the ELBO \meq{eq:lower-bound} at $q^{r}$,
\begin{equation}
\label{eq:em-elbo}
\begin{aligned}
&\mathcal F\bigl(q^{r},(\bm m,\bm\theta)\bigr)=\sum_{k=0}^K\hat n^{r}_k\log\pi_k+\mathrm{const}\\
&\quad+\sum_{k=1}^K\Bigl[\tfrac{L\hat n^{r}_k}{2}\log(1-4\eta_k^2)+\tfrac{\omega_k}{2}\sum_{i=1}^L\tilde m_{k,i}w^{r}_{k,i}\Bigr],
\end{aligned}
\end{equation}
where the constant collects $-nKL\log2$ and the entropy of $q^{r}$, neither of which depends on $(\bm m,\bm\theta)$. The bound separates over $\bm\pi$ and the pairs $(\bm m_k,\eta_k)$.

\emph{Mixing proportions.} Maximizing $\sum_k\hat n^{r}_k\log\pi_k$ subject to $\sum_k\pi_k=1$ gives $\pi_k\propto \hat n^{r}_k$, and $\sum_k\hat n^{r}_k=n$ gives the update of $\pi_k$ in \meq{eq:mstep-pi}.

\emph{Bits.} For $0<\eta_k<\frac12$, we have $\omega_k>0$, so the bracketed term for key $k$ is maximized by $\tilde m_{k,i}=\operatorname{sign}(w^{r}_{k,i})$ for every $i$, regardless of $\eta_k$; this is \meq{eq:mstep-m}, which breaks ties in favor of $0$. This bracketed term then equals $\frac{L\hat n^{r}_k}{2}\log(1-4\eta_k^2)+\frac{\omega_k}{2}\mu^{r}_k$ with $\mu^{r}_k=\sum_i\tilde m^{r+1}_{k,i}w^{r}_{k,i}=\sum_i\lvert w^{r}_{k,i}\rvert$.

\emph{Biases.} Since $d\omega_k/d\eta_k=4/(1-4\eta_k^2)$, the derivative of this bracketed term with respect to $\eta_k$ is
\begin{equation}
\label{eq:eta-derivative}
\frac{2\mu^{r}_k-4L\hat n^{r}_k\eta_k}{1-4\eta_k^2},
\end{equation}
which, since $\hat n^{r}_k>0$, is positive below $\mu^{r}_k/(2L\hat n^{r}_k)$ and negative above it. If $0<\mu^{r}_k<L\hat n^{r}_k$, the maximizer is therefore $\eta_k=\mu^{r}_k/(2L\hat n^{r}_k)$, which is the update of $\eta_k$ in \meq{eq:mstep-pi}. If $\mu^{r}_k=0$, this term decreases from $\eta_k=0$; if every vote with a positive weight agrees with its updated bit, $\mu^{r}_k=L\hat n^{r}_k$ and it increases up to $\eta_k=\frac12$. In both cases, the update of $\eta_k$ in \meq{eq:mstep-pi} returns the corresponding endpoint, which the bias interval $[\eta_{\min},\eta_{\max}]$ of Section~\mref{sec:protocol} excludes.

\section{Derivation of the Chain-VEM Updates}
\label{app:chain}

This appendix derives the updates of Chain-VEM from its complete-data log-likelihood \meq{eq:chain-cdll}. It then shows that Chain-VEM reduces to VEM and to the EM decoder under the restrictions of Section~\mref{sec:complexity}.

\subsection{Update of \texorpdfstring{$q(\bm z)$}{q(z)}}
\label{app:chain-qz}
By \meq{eq:mf-1} with $\bm h_1=\bm z$ and $\bm h_2=\bm m$, $q(\bm z)$ is proportional to the exponential of the expectation of \meq{eq:chain-cdll} with respect to $q(\bm m)$. The final expression in \meq{eq:chain-cdll} is linear in each $\tilde m_{k,i}$, so the expectation replaces $\tilde m_{k,i}$ by its mean $v_{k,i}^{r}$ under $q_{\bm m}^{r}$, and its exponential is \meq{eq:qS} with \meq{eq:phi}. The state marginals $g_{t,k}^{r}$ and the pairwise marginals $\chi_{t,jk}^{r}$ of $q_{\bm z}^{r}$ follow from the forward--backward recursions \cite{rabiner1989}. Let $\bm\phi_t^{r}=(\phi_t^{r}(0),\ldots,\phi_t^{r}(K))^\top$, let $\operatorname{norm}$ normalize a vector to unit sum and let $\odot$ denote entrywise multiplication. The scaled forward vectors $\bm f_t^{r}$, the scaled backward vectors $\bm b_t^{r}$ and the marginals are
\begin{align}
\bm f_1^{r}&=\operatorname{norm}(\bm\pi^{(1)}\odot\bm\phi_1^{r}),\label{eq:fb-f1}\\
\bm f_t^{r}&=\operatorname{norm}\bigl(((\bm P^{r})^\top\bm f_{t-1}^{r})\odot\bm\phi_t^{r}\bigr),\quad t=2,\ldots,n,\label{eq:fb-ft}\\
\bm b_n^{r}&=\bm1,\label{eq:fb-bn}\\
\bm b_t^{r}&=\operatorname{norm}\bigl(\bm P^{r}(\bm\phi_{t+1}^{r}\odot\bm b_{t+1}^{r})\bigr),\quad t=n-1,\ldots,1,\label{eq:fb-bt}\\
g_{t,k}^{r}&\propto f_t^{r}(k)b_t^{r}(k),\label{eq:fb-g}\\
\chi_{t,jk}^{r}&\propto f_{t-1}^{r}(j)[\bm P^{r}]_{jk}\phi_t^{r}(k)b_t^{r}(k),\quad t=2,\ldots,n,\label{eq:fb-chi}
\end{align}
with $g_{t,k}^{r}$ normalized over $k$ and $\chi_{t,jk}^{r}$ over $(j,k)$.

\subsection{Update of \texorpdfstring{$q(\bm m)$}{q(m)}}
\label{app:chain-qm}
By \meq{eq:mf-2}, $q(\bm m)$ is proportional to the exponential of the expectation of \meq{eq:chain-cdll} with respect to $q_{\bm z}^{r}$. This expectation is $\frac12\sum_{k,i}\omega_k^{r}w_{k,i}^{r}\tilde m_{k,i}$ plus terms that do not depend on $\bm m$, so its exponential is \meq{eq:soft-bit}, in which each factor involves one bit. Normalizing each factor over $\tilde m_{k,i}=\pm1$ gives $q_{\bm m}^{r+1}(m_{k,i}=1)=\sigma(\omega_k^{r}w_{k,i}^{r})$, so the mean of $\tilde m_{k,i}$ under $q_{\bm m}^{r+1}$ is $v_{k,i}^{r+1}=\tanh(\omega_k^{r}w_{k,i}^{r}/2)$.

\subsection{Parameter Update}
\label{app:chain-param}
This subsection shows that the updates \meq{eq:T-update} and \meq{eq:eta-update} are the unique maximizers of \meq{eq:mstep-problem} and that every iterate has a positive $\bm P^{r}$ and biases in $[0,\frac12)$. Suppose that $n\ge2$, that $\bm\pi^{(1)}$ and $\bm P^{r}$ have positive entries and that $0\le\eta_k^{r}<\frac12$ for every $k$. Then $\bm\phi_t^{r}$ is positive by \meq{eq:phi}, and $\bm f_t^{r}$, $\bm b_t^{r}$, $g_{t,k}^{r}$ and $\chi_{t,jk}^{r}$ are positive by \eqref{eq:fb-f1}--\eqref{eq:fb-chi}, so the counts $\hat n_k^{r}$ and $\hat n_{jk}^{r}$ are positive. In \meq{eq:mstep-problem}, the rows of $\bm P$ separate, and maximizing $\sum_k\hat n_{jk}^{r}\log[\bm P]_{jk}$ subject to $\sum_k[\bm P]_{jk}=1$ gives \meq{eq:T-update}, which is positive. Expanding ${\log(1-4\eta_k^2)}$, the $k$th term of the second sum in \meq{eq:mstep-problem} is
\begin{equation}
\label{eq:bias-objective}
\begin{aligned}
&\tfrac12(L\hat n_k^{r}+\mu_k^{r})\log(1+2\eta_k)\\
&\quad+\tfrac12(L\hat n_k^{r}-\mu_k^{r})\log(1-2\eta_k).
\end{aligned}
\end{equation}
By \meq{eq:factorize}, $\mu_k^{r}=\sum_{i=1}^Lv_{k,i}^{r+1}w_{k,i}^{r}$. Since $\omega_k^{r}\ge0$, each product $v_{k,i}^{r+1}w_{k,i}^{r}$ is nonnegative and strictly less than $\hat n_k^{r}$ because $\lvert v_{k,i}^{r+1}\rvert<1$ and $\lvert w_{k,i}^{r}\rvert\le\hat n_k^{r}$, so $0\le\mu_k^{r}<L\hat n_k^{r}$. The derivative of \eqref{eq:bias-objective} has the form \eqref{eq:eta-derivative}, with the $\mu_k^{r}$ and $\hat n_k^{r}$ of Chain-VEM. It is positive below $\mu_k^{r}/(2L\hat n_k^{r})\in[0,\frac12)$ and negative above it, so the unique maximizer is \meq{eq:eta-update} and $0\le\eta_k^{r+1}<\frac12$. By induction, starting from a positive $\bm P^{0}$ and $0\le\eta_k^{0}<\frac12$, these conditions hold at every iteration.

\subsection{Reduction to VEM and EM}
\label{app:chain-reduce}
This subsection proves the two reductions stated in Section~\mref{sec:complexity}. If $\bm P=\bm 1\bm\pi^\top$ and $\bm\pi^{(1)}=\bm\pi$, then $\Pr(\bm z;\bm\theta)=\prod_{t=1}^n\pi_{z_t}$. The update \meq{eq:qS} of $q(\bm z)$ then factorizes over the tokens as $g_{t,k}^{r}\propto\pi_k^{r}\phi_t^{r}(k)$, and maximizing $\mathcal F$ over $\bm\pi$ gives the update of $\pi_k$ in \meq{eq:mstep-pi}, so Chain-VEM reduces to VEM. Now restrict $q(\bm m)$ to point masses. Their entropy is zero and the message prior is uniform, so $\mathcal F$ equals, up to an additive constant, the ELBO of EM with the messages among the parameters. At a point mass on $\bm m^{r}$, each $v_{k,i}^{r}$ is $\pm1$, so $\phi_t^{r}(k)=2^{KL}\Pr(\bm Y_t|z_t=k;\bm m^{r},\bm\theta^{r})$ by \eqref{eq:em-emission} and \eqref{eq:log-identity}, and the update of $q(\bm z)$ is the posterior \meq{eq:estep}. Maximizing over $\bm m$, $\bm\pi$ and $\eta_k$ then gives \meq{eq:mstep-pi} and \meq{eq:mstep-m}.

\section{Proof of Proposition~\mref{prop:convergence}}
\label{app:prop1}

\subsection{Updates \texorpdfstring{\meq{eq:T-update} and \meq{eq:eta-update}}{(42) and (43)}}
\label{app:prop1-exact}
Throughout, $n\ge2$, $\bm\pi^{(1)}$ is positive, and Chain-VEM starts from a positive $\bm P^{0}$ and biases $0\le\eta_k^{0}<\frac12$. By Appendix~\ref{app:chain-param}, every iterate then has a positive $\bm P^{r}$ and $0\le\eta_k^{r}<\frac12$, and the counts $\hat n_k^{r}$ and $\hat n_{jk}^{r}$ are positive. The proof has four steps.

\emph{Step 1: The ELBO values converge.} Each update maximizes $\mathcal F$ over its block with the others fixed, so $\mathcal F$ does not decrease. Moreover, $\mathcal F(q,\bm\theta)\le\ell(\bm\theta)$ by \meq{eq:gap}, and $\ell(\bm\theta)\le0$ because $p(\bm Y;\bm\theta)$ is a probability. The ELBO values are thus nondecreasing and bounded above, so they converge.

\emph{Step 2: Each block has a unique maximizer.} By \eqref{eq:mf-kl}, the updates of $q(\bm z)$ and $q(\bm m)$ are the unique maximizers over their blocks. Since the counts are positive, each row update of $\bm P$ maximizes a strictly concave function on the simplex, and \eqref{eq:bias-objective} is strictly concave in $\eta_k$.

\emph{Step 3: A limit point is a fixed point.} Let $q^{r}$, $r\ge1$, be the product of $q_{\bm z}^{r-1}$ and $q_{\bm m}^{r}$, and let $T$ be the one-iteration mapping, so that $(q^{r+1},\bm\theta^{r+1})=T(q^{r},\bm\theta^{r})$. Let $(q^\star,\bm\theta^\star)$ be a limit point with positive $\bm P$ and every $\eta_k<\frac12$. Near this point, the $\phi_t(k)$ of \meq{eq:phi}, the forward--backward marginals and the counts are positive and continuous, as in Appendix~\ref{app:chain-param}, so $T$ and $\mathcal F$ are continuous there. By Step~2, $\mathcal F(T(q,\bm\theta))>\mathcal F(q,\bm\theta)$ unless $T(q,\bm\theta)=(q,\bm\theta)$. Along a subsequence of iterates that converges to $(q^\star,\bm\theta^\star)$, both $\mathcal F(q^{r},\bm\theta^{r})$ and $\mathcal F(q^{r+1},\bm\theta^{r+1})=\mathcal F(T(q^{r},\bm\theta^{r}))$ tend to the limit of the ELBO values. Hence $\mathcal F(T(q^\star,\bm\theta^\star))=\mathcal F(q^\star,\bm\theta^\star)$ and $T(q^\star,\bm\theta^\star)=(q^\star,\bm\theta^\star)$.

\emph{Step 4: A fixed point is a stationary point.} At this fixed point, each block maximizes $\mathcal F$ with the others fixed. Moreover, $q^\star(\bm z)>0$ for every $\bm z$ by \meq{eq:qS}, and the probabilities $q^\star(m_{k,i}=1)$ lie in $(0,1)$ by \meq{eq:soft-bit}, so $\mathcal F$ is differentiable there. The first-order conditions of all blocks therefore hold. Since the feasible set of \meq{eq:vem-problem} is the product of those of the blocks, these conditions together are the stationarity conditions of \meq{eq:vem-problem}.

\subsection{Updates \texorpdfstring{\meq{eq:T-update-safe} and \meq{eq:eta-update-safe}}{(44) and (45)}}
\label{app:prop1-safe}
With the updates \meq{eq:T-update-safe} and \meq{eq:eta-update-safe}, the same four steps apply to $\mathcal F_\epsilon=\mathcal F+\epsilon\sum_{j,k}\log[\bm P]_{jk}$ with each $\eta_k$ restricted to $[\eta_{\min},\eta_{\max}]$. Since $\log[\bm P]_{jk}\le0$, we have $\mathcal F_\epsilon\le\mathcal F\le0$. Each row update \meq{eq:T-update-safe} maximizes the strictly concave function $\sum_k(\hat n_{jk}^{r}+\epsilon)\log[\bm P]_{jk}$ on the simplex, and \meq{eq:eta-update-safe} maximizes the strictly concave function \eqref{eq:bias-objective} over this interval, so both maximizers are unique. The counts $\hat n_{jk}^{r}$ of a row sum to at most $n-1$, so every entry of $\bm P^{r+1}$ is at least $\epsilon/(n-1+(K+1)\epsilon)$, and every $\eta_k^{r+1}$ lies in $[\eta_{\min},\eta_{\max}]\subset(0,\frac12)$. Every limit point therefore has a positive $\bm P$ and biases below $\frac12$, and Steps~3 and~4 show that it is a stationary point of $\mathcal F_\epsilon$ over $\mathcal Q$, the transition matrices and the bias interval.

\section{Proof of Proposition~\mref{prop:neff}}
\label{app:prop2}

Condition on $(\bm z,\bm m)$ and the weights. Since the weights are independent of the votes $y_{1,k,i},\ldots,y_{n,k,i}$ given $(\bm z,\bm m)$, these votes remain independent with probabilities given by \meq{eq:vote-model}. The terms $g_{t,k}y_{t,k,i}\tilde m_{k,i}$ are therefore independent, take values in $[-g_{t,k},g_{t,k}]$ and have means ${2\eta_kg_{t,k}\mathbb I\{z_t=k\}}$, so their sum $w_{k,i}\tilde m_{k,i}$ has mean ${\bar w_k=2\eta_k\sum_{t:\,z_t=k}g_{t,k}}$. The weighted vote errs only if $w_{k,i}\tilde m_{k,i}\le0$. If $\bar w_k>0$, Hoeffding's inequality \cite[Th.~2]{hoeffding1963} gives
\begin{equation}
\label{eq:hoeffding-vote}
\Pr(w_{k,i}\tilde m_{k,i}\le0)\le\exp\Bigl(-\frac{2\bar w_k^2}{\sum_t(2g_{t,k})^2}\Bigr)=e^{-2\eta_k^2N_k}.
\end{equation}
If $\bar w_k=0$, then $\eta_k^2N_k=0$ and the bound is one.

\bibliographystyle{IEEEtran}
\bibliography{references}

\end{document}